\documentclass[a4paper,11pt]{article}
\usepackage{jheppub}
\usepackage[T1]{fontenc}
\usepackage{lmodern,mathtools,placeins,physics}
\newcommand{\nn}{\nonumber}

\allowdisplaybreaks[1]
\usepackage[shadow,textwidth=2.6cm]{todonotes}
\usepackage{ifthen}
\reversemarginpar
\newcounter{todocounter}
\definecolor{aqua}{rgb}{0.0, 1.0, 1.0}
\colorlet{hpjcolor}{blue!40!white}

\newcommand{\hpjinline}[2][]{
	\ifthenelse { \equal {#1} {} }
	{ \def\temp {#2} }  
	{ \def\temp {#1} }   
\refstepcounter{todocounter}\todo[color=hpjcolor,inline,caption={\textbf{\thetodocounter. HPJ} \temp}]{\textbf{\thetodocounter. HPJ:} #2}{}}

\preprint{USTC-ICTS/PCFT-26-96}

\title{Four-derivative Kerr and Kerr-Sen at arbitrary spin}

\author[a]{Peng-Ju Hu,}
\author[a,b]{Yi Pang,}
\author[a]{Robert J. Saskowski,}
\emailAdd{pengjuhu@tju.edu.cn, pangyi1@tju.edu.cn, robert\_saskowski@tju.edu.cn}

\affiliation[a]{Center for Joint Quantum Studies and Department of Physics, School of Science,\\ Tianjin University, Tianjin 300350, China}
\affiliation[b]{Peng Huanwu Center for Fundamental Theory, Hefei, Anhui 230026, China}

\abstract{We obtain the four-derivative corrections to the Kerr solution embedded in heterotic supergravity as an exact function of the spin parameter. As special cases, this includes the corrections for dynamical Chern-Simons theory and Einstein-dilaton-Gauss-Bonnet theory. The corrected Kerr solution generically has a singular extremal horizon. Via an $O(2,1)$ transformation, this gives the four-derivative Kerr-Sen solution as an exact function of the spin parameter. We use this to obtain the exact thermodynamics and gravitational/electromagnetic multipole moments.}

\begin{document}
\maketitle
\section{Introduction}
General relativity provides a remarkably robust description of semiclassical gravitational physics. Nevertheless, Einstein's theory is nonrenormalizable, which indicates that we must view it as a low-energy description of some fundamental UV-completion of quantum gravity. Generically, at low energies, we expect an effective field theory of the form
\begin{equation}
    \mathcal L=\mathcal L_{2\partial}+\Lambda_c^{-2}\mathcal L_{4\partial}+\mathcal O\qty(\Lambda_c^{-4}),
\end{equation}
where the two-derivative action $\mathcal L_{2\partial}$ is given by the Einstein-Hilbert action coupled to an appropriate choice of matter ({\it{e.g.}}, the Standard Model, inflaton, hidden sector, {\it{etc.}}), and the higher-derivative corrections are suppressed by some large cutoff $\Lambda_c$.

Black holes have long played an important role in the study of general relativity, as the physics contained therein is fundamentally outside the scope of Newtonian gravity. Within this context, the Kerr black hole~\cite{Kerr:1965vyg} is one of the most important solutions. Nevertheless, it has proven difficult to obtain exact analytic expressions for rotating black hole solutions in the presence of higher-derivative corrections. Typically, one is forced to treat the solution as a perturbative expansion in the spin parameter~\cite{Cardoso:2018ptl,Cano:2019ore,Cano:2021rey}.%
\footnote{See also Ref.~\cite{Fernandes:2025vxg} for numerical approaches.}
Such perturbative expansions have been used extensively, including for computing multipole moments~\cite{Cano:2022wwo,Ma:2024ulp},
quasinormal modes~\cite{Cano:2023jbk,Cano:2024wzo,Cano:2024jkd,Cano:2024ezp}, quasi-periodic oscillations~\cite{Allahyari:2025bvf}, and thermodynamics~\cite{Ma:2025vjk,Cano:2021rey}. However, recently Ref.~\cite{Li:2026hpw} obtained six-, eight-, and ten-derivative corrections to Kerr in pure gravity (with no additional matter couplings) by transforming the Teukolsky equations into a complex scalar differential equation. 

This motivates us to apply a similar technique for Kerr embedded with matter couplings. In particular, string theory provides a rare example of a UV-complete theory of quantum gravity, and the low-energy limit gives a distinguished choice of effective field theory wherein the cutoff $\Lambda_c^{-2}=\alpha'$ is identified with the string scale. As such, we will study the embedding of Kerr into heterotic supergravity with four-derivative corrections, and we will truncate to a $U(1)$ subsector of the gauge group.  This provides a realistic candidate for phenomenological applications. In four dimensions, the two-form field dualizes to an axion, which may be combined with the dilaton to form a complex scalar. Although massless scalar fields are typically problematic, the weak equivalence principle is protected in scalar-tensor theories~\cite{Fierz:1956zz,Brans:1961sx,Damour:1992kf,Damour:1994zq, Catena:2006bd} and may provide a candidate for dynamical dark energy~\mbox{\cite{Bartolo:1999sq,Esposito-Farese:2000pbo,Gannouji:2006jm}} and inflation~\cite{Garcia-Bellido:1995him}. This has potential applications for inflationary cosmology~\cite{Sonner:2006yn,Catena:2007jf}, and models with such scalar content have been considered~\cite{Linde:1991km}.

When we keep one $U(1)$ gauge field, the most general stationary axisymmetric solution of the heterotic theory in four dimensions is Kerr-Sen~\cite{Rogatko:2010hf}. This solution was originally obtained in Ref.~\cite{Sen:1992ua} by performing an $O(2,1)$ transformation of the Kerr solution, where the $O(2,1)$ hidden symmetry arises from the T-duality of the parent heterotic string theory. The Kerr-Sen solution is indeed a natural candidate for comparison with observational tests. In particular, much existing work has focused on black hole shadows~\cite{Dastan:2016bfy,Cvetic:2017zde,Narang:2020bgo,Xavier:2020egv,Sahoo:2023czj,Feng:2024iqj}, but also considered were the effects on image positions, energy flux, redshift factors~\cite{Guo:2019lur}, polarization of light by axions~\cite{Narang:2020bgo}, orbital dynamics~\cite{Shahzadi:2022rzq}, and pulsar time delays~\cite{DellaMonica:2023ydm}. One might protest that we do not see charged black holes in the night sky; however, spinning black holes in magnetic fields will accrete a stable electric charge~\cite{Wald:1974np,Levin:2018mzg}, as will black holes boosted through a magnetic field~\cite{Adari:2021qmx}. Various astrophysical sources of magnetic fields include central galactic magnetic fields, neutron stars, and magnetized accretion disks. Moreover, current observational bounds on electric charges of black holes are rather weak; for example, the current bound on the charge of Sgr A* is $Q\lesssim 3\times 10^8$ C~\cite{Zajacek:2018ycb,Zajacek:2018vsj}. Thus, it is not unreasonable to expect that we may observe a (lightly) charged black hole. Of course, this assumes that the Maxwell field corresponds to the electromagnetic $U(1)$ of the Standard Model. Alternatively, one might take the perspective that the gauge field lives in the hidden sector, in which case we would not expect to observe it. Here, we will be agnostic about the physical interpretation of the gauge field.

Recently, Refs.~\cite{Hu:2025aji,Xia:2025lvn} extended the original solution generation procedure of Ref.~\cite{Sen:1992ua} to the four-derivative level, allowing the authors to obtain the corrections to Kerr-Sen. 
Of particular interest for astrophysical observations, while the gravitational (and electromagnetic) multipole moments of the Kerr-Sen solution match those of Kerr(-Newman) at the two-derivative level, the authors showed that the four-derivative multipole moments are structurally distinct. Such multipole moments serve as a test of the deviation of quantum gravity from general relativity~\cite{Bena:2020see,Bianchi:2020bxa,Bianchi:2020miz,Bah:2021jno} and upcoming extreme mass ratio inspiral (EMRI) experiments~\cite{LISA:2017pwj,Barack:2006pq,Cardoso:2016ryw,Babak:2017tow,Ryan:1995wh,Krishnendu:2018nqa} may soon be able to probe the multipole structure of black holes precisely. Nevertheless, the seed solution used in~\mbox{\cite{Hu:2025aji,Xia:2025lvn}} was the four-derivative Kerr solution embedded in heterotic supergravity, which was necessarily written perturbatively in the spin parameter, an expansion around zero spin that becomes unreliable close to extremality. This is unfortunate, since 70\% of black holes in the night sky are maximally rotating, and more than 80\% have a spin parameter greater than $0.8$~\cite{Volonteri:2004cf}.

In this paper, we obtain the four-derivative corrections to the Kerr solution embedded in heterotic supergravity as an exact function of the spin parameter, which is our key result. The crucial insight is transforming the equations of motion into a single complex scalar equation with a differential operator that is related to the Teukolsky equation. This allows us to use the generating function found in~\cite{Li:2026hpw} to solve the equations of motion exactly in the spin parameter. Via~\cite{Hu:2025aji,Xia:2025lvn}, this then automatically yields the four-derivative Kerr-Sen solution as an exact function of the spin parameter. We then use this to compute the thermodynamics and multipole moments. From the requirement that the temperature vanishes at extremality, we also obtain the corrected extremality bound.

The rest of this paper is organized as follows. In Section~\ref{sec:solution}, we obtain the four-derivative Kerr and Kerr-Sen solutions. In Section~\ref{sec:th12}, we compute the thermodynamics, and in Section~\ref{sec:signed}, we reorganize the thermodynamics in terms of left- and right-moving natural variables. In Section~\ref{sec:multipoles}, we compute the gravitational and electromagnetic multipole moments. We conclude in Section~\ref{sec:disc} with some discussion and future directions. Some technical details are relegated to Appendices~\ref{app:explicitScalars} and~\ref{app:multiStuff}.

\section{Four-derivative solutions}\label{sec:solution}
\subsection{Four-derivative action}
We will be interested in heterotic supergravity reduced on $T^6$ to four dimensions and consistently truncated to a single $U(1)$ gauge field. The bosonic action is given by
\begin{equation}
    e^{-1}\mathcal L_{\rm het}=e^{-2\phi}\qty[R+4(\partial\phi)^2-\frac{1}{12}\tilde H_{\mu\nu\rho}
 \tilde H^{\mu\nu\rho}-\frac{1}{4}\mathcal F_{\mu\nu}\mathcal F^{\mu\nu}+\frac{\alpha'}{8}\qty(c_1\mathcal L_1+c_2\mathcal L_2)],\label{eq:hetAction}
\end{equation}
where $R$ is the Ricci scalar and $\omega$ is the Levi-Civita spin connection, and we have defined the three-form NS flux,
\begin{equation}
    \tilde H= \dd B-\frac{1}{2}\mathcal A\land \mathcal F+\frac{\alpha'}{4}\qty[c_1\omega_{3L}(\omega_-)-c_2\omega_{3L}(\omega_+)].
\label{eq:Htilde}
\end{equation}
Here, $\mathcal F=\dd\mathcal A$, $c_1$ and $c_2$ are dimensionless, and we have introduced the torsionful spin connection $\omega_\pm=\omega\pm\frac12 \tilde H$ with corresponding curvature given by $R(\omega_\pm)=\dd\omega_\pm+\omega_\pm\wedge\omega_\pm$.
The Lorentz-Chern-Simons form is defined by
\begin{equation}
    \omega_{3L}(\omega_\pm)=\Tr\left(\omega_\pm\wedge \dd\omega_\pm+\frac23\omega_\pm\wedge\omega_\pm\wedge\omega_\pm\right).
\end{equation}
Throughout this paper, we will take the metric to be mostly positive, with signature $(-+++)$. Note that the three-form flux satisfies the Bianchi identity
\begin{equation}
    \dd\tilde H=-\frac{1}{2}\mathcal F\land \mathcal F + \frac{\alpha'}{4}\qty[c_1\Tr R(\omega_-)\land R(\omega_-)-c_2\Tr R(\omega_+)\land R(\omega_+)].\label{eq:Bianchi}
\end{equation}
The two choices of four-derivative corrections are given by~\cite{Xia:2025lvn}%
\footnote{Note that $\mathcal L_2$ here is related to the $\mathcal L^{(-)}$ action of Ref.~\cite{Xia:2025lvn} by a flip $B\to-B$. We have chosen to flip the sign of $B$ here to have the same two-derivative action for both Lagrangians.}
\begin{align}
    \mathcal L_1&=R_{\mu\nu\rho\sigma}(\omega_-)R^{\mu\nu\rho\sigma}(\omega_-)
 -R_{\mu\nu\rho\sigma}(\omega_-)\mathcal F^{\mu\nu}\mathcal F^{\rho\sigma},\nonumber\\
    \mathcal L_2&=R_{\mu\nu\rho\sigma}(\omega_+)R^{\mu\nu\rho\sigma}(\omega_+)+\frac{1}{2}\mathcal F^4-\frac{1}{2}(\mathcal F^2)^2,\label{eq:HDlags}
\end{align}
where $\mathcal F^4=\mathcal F^{\mu\nu}\mathcal F_{\nu\rho}\mathcal F^{\rho\sigma}\mathcal F_{\sigma\mu}$.
Note that $\mathcal L_{2}$ preserves $\mathcal N=1$ supersymmetry in four dimensions and matches the form expected from Bergshoeff and de Roo~\cite{Bergshoeff:1988nn,Bergshoeff:1989de}, whereas $\mathcal L_{1}$ does not preserve any supersymmetry.

We will be interested in finding the corrections to the Kerr black hole, which has $\mathcal A=0$. In particular, unlike the case for the two-form $B$, we may consistently truncate $\mathcal A=0$ at the four-derivative level. The resulting action is given by
\begin{align}
    e^{-1}\mathcal L_{(0)}&=e^{-2\phi}\left[R+4(\partial\phi)^2-\frac{1}{12}\tilde H_{\mu\nu\rho}
 \tilde H^{\mu\nu\rho}\right.\nn\\
 &\qquad\qquad\left.+\frac{\alpha'}{8}\qty(c_1R_{\mu\nu\rho\sigma}(\omega_-)R^{\mu\nu\rho\sigma}(\omega_-)+c_2R_{\mu\nu\rho\sigma}(\omega_+)R^{\mu\nu\rho\sigma}(\omega_+))\right],\nn\\
 \tilde H&= \dd B+\frac{\alpha'}{4}\qty[c_1\omega_{3L}(\omega_-)-c_2\omega_{3L}(\omega_+)],\label{eq:hetAction0}
\end{align}
where we see that $\mathcal L_1$ and $\mathcal L_2$ are the same up to a flip $B\to-B$ when $\mathcal A=0$.

In four dimensions, the two-form $B$ is dual to a scalar $\varphi$. Following~\cite{Cano:2021rey,Ma:2025vnr}, we add a Lagrange multiplier
\begin{equation}
    \Delta\mathcal L\star1 =-\varphi\qty[\dd\tilde H-\frac{\alpha'}{4}\qty(c_1\Tr R(\omega_-)\land R(\omega_-)-c_2\Tr R(\omega_+)\land R(\omega_+))].
\end{equation}
We integrate out $\tilde H$, which performs the dualization 
\begin{equation}
    \tilde H_{\mu\nu\rho}=e^{2\phi}\qty[\epsilon_{\mu\nu\rho\sigma}\nabla^\sigma\varphi+\frac{3\alpha'}{4}\pdv{}{\tilde H^{\mu\nu\rho}}\,(c_1\mathcal L_1+c_2\mathcal L_2)],\label{eq:HvarphiRelation}
\end{equation}
and gives the action
\begin{align}
    e^{-1}\mathcal L_\varphi&=e^{-2\phi}\qty[R+4(\partial\phi)^2]-\frac{1}{2}e^{2\phi}(\partial\varphi)^2+\frac{\alpha'}{8}\mathcal L^{(4)}_\varphi,\nonumber\\
    \mathcal L^{(4)}_\varphi&=c_+e^{-2\phi}\qty[R_{\mu\nu\rho\sigma}R^{\mu\nu\rho\sigma}-6G_{\mu\nu}C^{\mu} C^{\nu}+\frac{7}{4}C^4-2(\nabla_{\mu} C_{\nu})^2-(\nabla_{\mu} C^{\mu})^2]\nn\\
    &\quad+c_-\varphi R_{\mu\nu\rho\sigma}\tilde{R}^{\mu\nu\rho\sigma},\label{eq:scalarActionString}
\end{align}
where $G_{\mu\nu}=R_{\mu\nu}-\frac{1}{2}g_{\mu\nu}R$ is the Einstein tensor, $\tilde{R}^{\mu\nu}{}_{\rho\sigma}$ is the Hodge dual of the Riemann tensor,
\begin{equation}
    \tilde{R}^{\mu\nu}{}_{\rho\sigma}=\frac{1}{2}\epsilon^{\mu\nu\lambda\tau}R_{\lambda\tau\rho\sigma},
\end{equation}
and we have defined $C_{\mu}=e^{2\phi}\nabla_{\mu}\varphi$ and $c_\pm=c_1\pm c_2$. After appropriate field redefinitions~\cite{Cano:2021rey}, $c_+=0$ corresponds to the dynamical Chern-Simons theory~\cite{Campbell:1990fu,Alexander:2009tp}, while $c_-=0$ corresponds to the Einstein-dilaton-Gauss-Bonnet theory~\cite{Boulware:1986dr,Kanti:1995vq,Torii:1996yi,Alexeev:1996vs}.
 
The action~\eqref{eq:scalarActionString} is in the string frame. It will be useful to perform a conformal scaling
\begin{equation}
    g_{\mu\nu}\to e^{2\phi}g_{\mu\nu},
\end{equation}
which gives us the scalar action in the Einstein frame
\begin{align}
    e^{-1}\mathcal L_{\varphi,\rm{E}}&=R-2(\partial\phi)^2-\frac{1}{2}e^{4\phi}(\partial\varphi)^2+\frac{\alpha'}{8}\mathcal L_{\varphi,\rm{E}}^{(4)},\nn\\
    \mathcal L_{\varphi,\rm{E}}^{(4)}&=c_+e^{-2\phi}\Bigg\{R_{\mu\nu\rho\sigma}R^{\mu\nu\rho\sigma}-4R^{\mu\nu}\left(4\nabla_{\mu}\phi\nabla_{\nu}\phi+C_{\mu} C_{\nu}\right)-R\left(4\Box\phi-4(\partial\phi)^2-3C^2\right)\nn\\
    &\qquad\qquad\quad+12(\partial\phi)^4+12(\Box\phi)^2+\frac{7}{4}C^4-12(\nabla_{\mu}\phi C^{\mu})^2-2C^2(\partial\phi)^2-8C^2\Box\phi\nn\\
    &\qquad\qquad\quad-16(\nabla_{\mu}\phi C^{\mu})\nabla_{\nu} C^{\nu}-3(\nabla_{\mu} C^{\mu})^2\Bigg\}+c_-\varphi R_{\mu\nu\rho\sigma}\tilde{R}^{\mu\nu\rho\sigma}.\label{eq:scalarActionEinstein}
\end{align}

\subsection{Four-derivative Kerr}
We now consider the Kerr black hole, which may be expressed in Boyer-Lindquist coordinates as
\begin{align}
    \dd s^2&=-\left(1-\frac{2\mu r}{\Sigma}\right)\dd t^2-\frac{4\mu ar(1-x^2)}{\Sigma}\,\dd t\,\dd y+\Sigma\left(\frac{\dd r^2}{\Delta}+\frac{\dd x^2}{1-x^2}\right)\nn\\
    &\quad+\qty(r^2+a^2+\frac{2\mu ra^2(1-x^2)}{\Sigma})(1-x^2)\,\dd y^2,\label{eq:Kerr}
\end{align}
where
\begin{equation}
    \Sigma=r^2+a^2x^2,\qquad \Delta=r^2-2\mu r+a^2.
\end{equation}
Note that we parametrize the azimuthal angle by $x=\cos \theta$. This is a stationary, axisymmetric, Ricci-flat vacuum solution of the two-derivative Einstein-Hilbert action with mass $\mu$ and angular momentum $J=a \mu$. There are two horizons of radius
\begin{equation}
    r_\pm=\mu\pm\sqrt{\mu^2-a^2},
\end{equation}
and extremality corresponds to $|a|=\mu$. As such, we define the spin parameter
\begin{equation}
    \chi=\frac{a}{\mu}.
\end{equation}
With $\phi=0$ and $B=0$,~\eqref{eq:Kerr} is a solution to the two-derivative heterotic theory given by $\mathcal L_{\rm het}$ (with $\alpha'=0$) in Eq.~\eqref{eq:hetAction0}, and with $\phi=0$ and $\varphi=0$, this is a solution to the two-derivative scalar theory given by $\mathcal{L}_{\varphi,\rm E}$ (with $\alpha'=0$) in Eq.~\eqref{eq:scalarActionEinstein}. 

We now want to find the corrections to the Kerr solution~\eqref{eq:Kerr} with respect to the four-derivative action~\eqref{eq:scalarActionEinstein}. Since $\phi$ and $\varphi$ are both zero at the two-derivative level and the Riemann-squared term is topological (up to a field redefinition), the metric receives no corrections in the Einstein frame. Writing
\begin{equation}
    \phi=\alpha'c_+\delta\phi,\qquad\varphi=\alpha'c_-\delta\varphi,\label{eq:scalarPerts}
\end{equation}
the equations of motion become
\begin{equation}
    \Box\delta\phi=\frac{1}{16}R_{\mu\nu\rho\sigma}R^{\mu\nu\rho\sigma},\qquad\Box\delta\varphi=-\frac{1}{8}R_{\mu\nu\rho\sigma}\tilde R^{\mu\nu\rho\sigma}.\label{eq:KerrEoms}
\end{equation}
As such, the equations of motion reduce to solving for the scalar field fluctuations around the Kerr background. Defining a complex modulus%
\footnote{If we define the complex modulus $\tau=\varphi+ie^{-2\phi}$, then the kinetic terms in \eqref{eq:scalarActionEinstein} become ${2(\partial\phi)^2+\tfrac{1}{2}e^{4\phi}(\partial\varphi)^2=\tfrac{1}{2}|\partial\tau|^2/(\operatorname{Im}\tau)^2}$. For the Kerr case, with vanishing two-derivative scalars, we have that $\tau=i[1-2\alpha'(c_1Z+c_2\bar Z)]+\mathcal O(\alpha'^2)$.} 
$Z=\delta\phi+\tfrac{i}{2}\delta\varphi$ and evaluating the curvature tensors on the Kerr metric~\eqref{eq:Kerr}, the equations of motion~\eqref{eq:KerrEoms} may be recast as
\begin{equation}
 {\cal D}Z=3\mu^2\frac{\bar\Gamma}{\Gamma^5},
 \label{eq:field-operator}
\end{equation}
where we have defined
\begin{equation}
    {\cal D}=\Gamma\bar\Gamma\Box=\partial_r(\Delta\partial_r)+\partial_x[(1-x^2)\partial_x],
 \qquad \Gamma=r+i ax,\qquad \bar\Gamma=r-i ax.
\end{equation}
This is supplemented by the requirement that $Z$ is regular on the horizon and decays to zero at infinity. Note that from~\eqref{eq:KerrEoms}, we find that $\delta\phi(r,-x)=\delta\phi(r,x)$ and $\delta\varphi(r,-x)=-\delta\varphi(r,x)$, so complex conjugation is equivalent to $x\to-x$. Importantly, the operator $\mathcal D$ is of the same form as that found in Ref.~\cite{Li:2026hpw} after transforming the Teukolsky equation to a complex scalar differential equation.

We may account for the source term in~\eqref{eq:field-operator} with a particular solution
\begin{equation}
    Z_p(\Gamma)=-\frac{\Gamma^2+\mu \Gamma+\mu^2}{4\mu \Gamma^3},
\end{equation}
which satisfies
\begin{equation}
    \mathcal D Z_p=3\mu^2\frac{\bar\Gamma}{\Gamma^5}+\frac{3\mu^2}{2\Gamma^4}+\frac{\mu}{2\Gamma^3}.
\end{equation}
To cancel the subleading poles, we make use of the generating function $\mathcal G(z)$ found in~\cite{Li:2026hpw},%
\footnote{Our generating function $\mathcal G(z)$ is related to the generating function $F$ in Eq.~(34) of Ref.~\cite{Li:2026hpw} by ${\mathcal{G}(z)=-F(r-\mu,x;\sqrt{\mu^2+z},ia)}$.}
which satisfies
\begin{equation}
    \mathcal D\mathcal G(z)=-\frac{1}{(\Gamma+\sqrt{\mu^2+z}-\mu)^{2}}.
\end{equation}
Explicitly, we have that
\begin{equation}
    \mathcal{G}(z)=\frac{1}{\sqrt {N_1(z)}}\text{arctanh}\frac{\sqrt{N_1(z)}}{N_2(z)},
\end{equation}
where
\begin{align}
    N_1(z)&=\qty( a^2-i a(r-\mu)x +\frac{z}{2})^2-a^2\Delta(1-x^2),\nn\\
    N_2(z)&=H+\frac{z}{2}+(r-r_-)\qty(\sqrt{\mu^2+z}-\mu ),\nn\\
    H&=\mu r+\sqrt{\mu^2-a^2}\,\Gamma.
\end{align}
With this, the solution is simply $Z=Z_p+\mu^4\mathcal G''(0)$. Explicitly, we find that
\begin{align}
 Z=Z_p(\Gamma)+\frac{1}{8r_+\Gamma}
       +\frac{(\Gamma+\mu)^2}{8H\Gamma^2}+\frac{\mu^4}{6H^3}\left[
  \frac{1}{1-\xi}
  -\frac15\left(2\xi+\frac{3a^2\Delta(1-x^2)}{H^2}\right)
  f(\xi)\right],
 \label{eq:Z}
\end{align}
where we have defined
\begin{equation}
 f(\xi)=\frac{5}{2\xi^2}\left(3+\frac{\xi}{1-\xi}
              -3\,\frac{\operatorname{arctanh}\sqrt \xi}{\sqrt \xi}\right),\qquad \xi=1-\frac{2\mu r_+(r-r_-)\Gamma}{H^2}.
 \label{eq:field-kernel}
\end{equation}
We note that $|\xi|<1$ throughout the exterior and $f(0)=1$. We have checked that this solution satisfies the equations of motion. We give the explicit expressions for ${\delta\phi=\Re Z}$ and $\delta\varphi=2\Im Z$ at arbitrary spin $\chi$ in Appendix~\ref{app:scalars}.

In the static limit, when $\chi=0$, we have $\Gamma=r$, $H=2\mu r$, $\xi=0$, and we recover the usual expressions for Schwarzschild,
\begin{equation}
    \delta\phi\vert_{\chi=0}=-\frac{1}{8\mu r}-\frac{1}{8r^2}-\frac{\mu}{6r^3},\qquad \delta\varphi\vert_{\chi=0}=0.
\end{equation}
At extremality, which corresponds to taking \(\chi=1\), we obtain the expressions in Appendix~\ref{app:extremalKerrScalars}. Notably, near the horizon, we find
\begin{align}
 \delta\phi\vert_{\chi=1,r\sim\mu}&=\frac{1}{4\mu^2}\ln\frac{2\mu}{r-\mu}-\frac{1}{8\mu^2}\ln(1+x^2)-\frac{5+x^2+7x^4+3x^6}{8\mu^2(1+x^2)^3}+\mathcal O\qty((r-\mu)\ln(r-\mu)),\nn\\
\delta\varphi\vert_{\chi=1,\,r\sim\mu}&=\frac{x(7-2x^2-x^4)}{4\mu^2(1+x^2)^3}-\frac{\arctan x}{2\mu^2}-\frac{3x(r-\mu)}{2\mu^3}
  \ln\!\left(\frac{r-\mu}{\mu}\right)
+\mathcal O\!\left(\frac{r-\mu}{\mu^3}\right).\label{eq:scalarChi1}
\end{align}
Thus, we see that the dilaton diverges as $r\to\mu$, which indicates that the extremal solution does not have a regular horizon. In particular, from~\eqref{eq:scalarPerts}, we see that the divergence is controlled by $c_+$ and is independent of $c_-$. However, although the axion perturbation \(\delta\varphi\) remains finite at the extremal horizon, its radial derivative \(\partial_r\delta\varphi\) diverges logarithmically as \(r\to\mu\).

We now wish to dualize the scalar $\varphi$ back to the two-form $B$, which we write as
\begin{equation}
    B=\alpha'c_-\Lambda\,\dd t\land\dd y.\label{eq:KerrB}
\end{equation}
From~\eqref{eq:HvarphiRelation}, we find that $\Lambda$ must satisfy
\begin{align}
 \partial_x\Lambda&=-\Delta\,\partial_r \delta\varphi
                        -\frac14\omega_{3L}(\omega)_{xty},&
 \partial_r\Lambda&=(1-x^2)\partial_x \delta\varphi
                        -\frac14\omega_{3L}(\omega)_{rty},
 \label{eq:field-dual}
\end{align}
where $\omega_{3L}$ is evaluated on the two-derivative Kerr solution. We fix the gauge to be $\lim_{r\to\infty}\Lambda=0$. Then $\Lambda$ is given by
\begin{equation}
 \Lambda=-\frac{a\mu r}{(r^2+a^2)^2}
    +\Lambda_\omega+2\operatorname{Im}\mathcal I_Z ,
 \label{eq:field-Lambda}
\end{equation}
where
\begin{align}
 \Lambda_\omega&=\frac{\mu}{2a}\bigg[
 \frac{2a^2r^2(r-3\mu)+\mu r^4+a^4(2r+\mu)}{(r^2+a^2)^3}
 \nonumber\\
 &\qquad\quad+\frac{-\mu r^4+a^2r^2(r-3rx^2+6\mu x^2)
                  +a^4[rx^2(-3+x^2)-\mu x^4]}{\Sigma^3}\bigg],\nn\\
 i a\,\mathcal I_Z&=-\Delta[Z_{\rm p}(\Gamma)-Z_{\rm p}(r+i a)]
   -\frac{\mu(r+i a+\mu)}{4(r+i a)^2}+\frac{\mu}{8}\left[
 \frac{r_++i a+\mu}{(r_++i a)^2}
 +\frac{\Gamma+\mu}{\Gamma^2}
 -\frac{r_+-i a+\mu}{(r_+-i a)^2}\right]\nonumber\\
 &\quad-\big[a^2-i a(r-\mu)x\big]\big[Z-Z_{\rm p}(\Gamma)\big]\nonumber\\
 &\quad+\frac{\mu^3(r+\sqrt{\mu^2-a^2})}{2H^2(1-\xi)}
 -\frac{\mu^4[a^2-i a(r-\mu)x]}{3H^3}
    \left[\frac1{1-\xi}+\frac{\xi}{5}f(\xi)\right].
 \label{eq:field-primitive}
\end{align}
Note that $\mathcal I_Z$ satisfies \(\partial_x\mathcal I_Z=-\Delta\partial_r Z\).

\subsection{Four-derivative Kerr-Sen}
The two-derivative Kerr-Sen solution was originally obtained in Ref.~\cite{Sen:1992ua} by embedding the Kerr solution~\eqref{eq:Kerr} into heterotic supergravity~\eqref{eq:hetAction} (with $\alpha'=0$) and applying an $O(2,1)$ solution-generating duality transformation along the time direction. This yields the string-frame solution
\begin{align}
 \dd s_0^2={}&\frac{\Sigma}{\Upsilon^2}
 \qty[-\Delta\qty(\dd t-a(1-x^2)\dd y)^2
 +(1-x^2)\big((r^2+a^2+2\mu r s_\beta^2)\dd y-a\dd t\big)^2]\nonumber\\
 &+\Sigma\left(\frac{\dd r^2}{\Delta}+\frac{\dd x^2}{1-x^2}\right),\nonumber\\
 \mathcal A_0={}&\frac{\sqrt2\mu r\sigma_\beta}{\Upsilon}(\dd t-a(1-x^2)\dd y),
 \qquad e^{-2\phi_0}=\frac{\Upsilon}{\Sigma},\qquad
 B_0=\frac{2\mu ar(1-x^2) s_\beta^2}{\Upsilon}\,\dd t\wedge\dd y,
 \label{eq:boost2-background}
\end{align}
where we have defined
\begin{equation}
    \Upsilon=\Sigma+2\mu r s_\beta^2,\qquad s_\beta=\sinh\frac\beta2,\qquad c_\beta=\cosh\frac\beta2,\qquad\sigma_\beta=\sinh\beta.
\end{equation}
When $\beta=0$, the Kerr-Sen solution~\eqref{eq:boost2-background} reduces to the Kerr solution~\eqref{eq:Kerr}.

The four-derivative Kerr-Sen solution was found in Refs.~\cite{Hu:2025aji,Ma:2025vnr} as a closed-form expression in terms of $\delta\phi$ and $\Lambda$ (see Sec.~IIIA of Ref.~\cite{Ma:2025vnr}). As such, the Kerr solution that we have just found at arbitrary $\chi$ automatically extends to a Kerr-Sen solution at arbitrary $\chi$. We define
\begin{align}
 \widetilde\Delta&=\Sigma-2\mu r,\qquad
 \Xi=(\Sigma-\mu r)\cosh\beta+\mu r,\qquad
 \varpi=r^4-6a^2r^2x^2+a^4x^4,
 \label{eq:field-charged-def}
\end{align}
and write the four-derivative Kerr-Sen solution as
\begin{align}
 g_{\mu\nu}&=g_{0\mu\nu}+\alpha'\delta g_{\mu\nu},&
 \phi&=\phi_0+\alpha'\delta\phi',\nonumber\\
 \mathcal A&=\mathcal A_0+\alpha'(\delta\mathcal A_t\,\dd t+
                            \delta\mathcal A_y\,\dd y),&
 B&=B_0+\alpha'\delta B_{ty}\,\dd t\wedge\dd y .
 \label{eq:joint-charged}
\end{align}
The dilaton corrections are then given by
\begin{equation}
    \delta\phi'=c_+\frac{\Sigma c_\beta^2}{\Upsilon}\delta\phi
 +\frac{\mu^2\varpi}{4\Sigma^3\Upsilon^2}
 \left[c_+\Xi s_\beta^2-(c_1+\tfrac32c_2)\Sigma\sigma_\beta^2\right],
\end{equation}
where $\delta\phi$ is as in~\eqref{eq:Z}. The metric corrections are given by
\begin{align}
 \delta g_{rr}
 &=c_+\left[\frac{2\Sigma}{\Delta} \delta\phi
        -\frac{\mu^2\sigma_\beta^2(r^2-a^2x^2)^2}{2\Delta\Sigma\Upsilon^2}\right],
 \qquad
 \delta g_{xx}
 =c_+\left[\frac{2\Sigma}{1-x^2} \delta\phi+
             \frac{2a^2\mu^2r^2x^2\sigma_\beta^2}{(1-x^2)\Sigma\Upsilon^2}\right],
 \nn\\
 \delta g_{tt}&=-c_+\frac{2\Sigma\widetilde\Delta\,\Xi}{\Upsilon^3}\delta\phi
 +\frac{\mu^2}{2\Sigma^2\Upsilon^4}\bigg\{
  -2c_+\varpi\cosh\beta\,s_\beta^2(\Upsilon^2-\mu^2r^2\sigma_\beta^2)
 \nonumber\\
 &\quad+c_+\sigma_\beta^2
  \big[4a^2r^2x^2(2\Delta-\widetilde\Delta)\Sigma+2\mu r\Xi\varpi\big]
   +\sigma_\beta^2\Sigma\varpi
   \big[c_+(\Delta-\mu r)+c_2\widetilde\Delta\big]\bigg\},\nn\\
 \delta g_{ty}={}&
 -a(1-x^2)\left(\delta g_{tt}+\frac{1-x^2}{\Upsilon}\delta g_{xx}\right)
 -\frac{\Sigma\widetilde\Delta s_\beta^2}{\Upsilon^2}
    \left(4c_+a(1-x^2) \delta\phi+c_-\Lambda\right)
 \nonumber\\
 &-\frac{c_+a\mu^2(1-x^2)\widetilde\Delta s_\beta^4\varpi}{\Sigma^2\Upsilon^3}
 +\frac{c_-a\mu s_\beta^2}{4r\Sigma\Upsilon^2}
 \left[(1-x^2)\varpi\left(\frac{2\widetilde\Delta}{\Upsilon}-1\right)
       +\widetilde\Delta\big(r^2(1-5x^2)-a^2x^2(1-x^2)\big)\right],
 \nn\\[3pt]
 \delta g_{yy}={}&
 -2a(1-x^2)\,\delta g_{ty}+(1-x^2)^2\big(\delta g_{xx}-a^2\delta g_{tt}\big)
 -\frac{2a(1-x^2)\Sigma s_\beta^2}{\Upsilon}
    \left(2c_+a(1-x^2) \delta\phi+c_-\Lambda\right)
 \nonumber\\
 &-\frac{c_+a^2\mu^2 (1-x^2)^2s_\beta^4\varpi}{\Sigma^2\Upsilon^2}
 +\frac{c_-a^2\mu (1-x^2) s_\beta^2}{2r\Sigma\Upsilon}
  \left[\frac{(1-x^2)\varpi}{\Upsilon}+r^2(1-5x^2)-a^2x^2(1-x^2)\right].
 \label{eq:boost2-angular}
\end{align}
The gauge field and two-form corrections are given by
\begin{align}
 \delta\mathcal A_t={}&
 -\frac{\sigma_\beta}{\sqrt{2}\,\Upsilon^2}
 \left[
 2c_+\Sigma\widetilde\Delta \delta\phi+\frac{c_-\mu^2\varpi}{2\Sigma^2}
 +\frac{c_1\mu^2s_\beta^2}{\Upsilon}
 \left(\Delta+\widetilde\Delta
      -\frac{12a^2r^2x^2\widetilde\Delta}{\Sigma^2}\right)
 \right],\nn\\
 \delta\mathcal A_y={}&
 -a(1-x^2)\,\delta\mathcal A_t
 -\frac{\Sigma\sigma_\beta}{\sqrt{2}\,\Upsilon}
    \left(2c_+a(1-x^2) \delta\phi+c_-\Lambda\right)
 \nonumber\\
 &+\frac{c_-a\mu r\sigma_\beta}{2\sqrt{2}\,\Sigma^2\Upsilon}
     \big[r^2(1-3x^2)-a^2x^2(3-x^2)\big]
 +\frac{c_1a\mu^2 (1-x^2)\sigma_\beta s_\beta^2}{\sqrt{2}\,\Sigma^2\Upsilon^2}
     (4a^2r^2x^2-\varpi),\nn\\
 \delta B_{ty}={}&
 -\frac{s_\beta}{\sqrt{2}\,c_\beta}\,\delta\mathcal A_y
 +c_-\frac{\Sigma}{\Upsilon}\Lambda
 \nonumber\\
 &+\frac{c_1a\mu s_\beta^2}{2r\Sigma\Upsilon^2}
 \left[(1-x^2)\varpi+\widetilde\Delta\big(r^2(1-5x^2)-a^2x^2(1-x^2)\big)
      +\frac{2\mu r\Sigma s_\beta^2\Delta (1-x^2)}{\Upsilon}\right].
 \label{eq:joint-bty}
\end{align}
All other gauge field and two-form components vanish in this gauge.

\section{Thermodynamics}
\label{sec:th12}
We now turn to computing the thermodynamics for the Kerr-Sen black hole. We will use the convention that $G_N=1$. Since the Kerr-Sen solution is asymptotically flat, the mass $M$, angular momentum $J$, and electric charge $Q$ can be read off from the (Einstein frame) metric and gauge field in the following large $r$ expansion
\begin{equation}
    g^{(E)}_{tt}=-1+\frac{2M}{r}+\mathcal O(r^{-2}),\qquad g^{(E)}_{ty}=-2J\frac{1-x^2}{r}+\mathcal O(r^{-2}),\qquad \mathcal A_t=\frac{4Q}{r}+\mathcal O(r^{-2}).
\end{equation}
As $r\to\infty$, the seed scalars become simply
\begin{align}
 \delta\phi&=-\frac{1-\zeta^2}{8\mu r}+\mathcal O(r^{-2}),&
 \Lambda&=-\frac{\zeta(5-2\zeta^2+\zeta^4)(1-x^2)}{8(1+\zeta^2)r}
             +\mathcal O(r^{-2}),
 \label{eq:th12-far-seed}
\end{align}
where the parameter
\begin{equation}
    \zeta=\frac{a}{r_+}=\frac{\chi}{1+\sqrt{1-\chi^2}}
\end{equation}
relates the horizons as $r_-=\zeta^2r_+$.
Thus, we read off the four-derivative-corrected charges as
\begin{align}
    M&=M^{(0)}+\alpha'\delta M,&M^{(0)}&=\mu c_\beta^2,&\delta M&=\frac{c_+s_\beta^2(1-\zeta^2)}{8\mu},\nn\\
    Q&=Q^{(0)}+\alpha'\delta Q,&Q^{(0)}&=\frac{\mu s_\beta c_\beta}{\sqrt{2}},&\delta Q&=\frac{c_+s_\beta c_\beta(1-\zeta^2)}{8\sqrt{2}\mu}, \nn\\
    J&=J^{(0)}+\alpha'\delta J,&J^{(0)}&=a\mu c_\beta^2,&\delta J&=-\frac{c_-s_\beta^2\zeta(5-2\zeta^2+\zeta^4)}{16(1+\zeta^2)}.\label{eq:unshiftedCharges}
\end{align}

The horizon lies at $r_+=\mu+\sqrt{\mu^2-a^2}$ and is generated by the Killing vector ${\xi_H=\partial_t+\Omega_H\partial_y}$. The angular velocity $\Omega_H$, temperature $T$, and electric potential $\Phi$ are then determined by
\begin{equation}
 \Omega_H=-\left.\frac{g^{(E)}_{ty}}{g^{(E)}_{yy}}\right|_{r_+},
 \qquad (2\pi T)^2=-\left.\frac{g^{(E)\mu\nu}\,\partial_{\mu}\xi^{2}_H\,\partial_{\nu}\xi^{2}_H}
    {4\xi^{2}_H}\right|_{r_+}\,,
 \qquad \Phi=\left.\xi_H^\mu\mathcal A_\mu\right|_\infty^{r_+},
 \label{eq:th12-horizon-projection}
\end{equation}
where the metric $g^{(E)}_{\mu\nu}$ is in the Einstein frame. From~\eqref{eq:th12-horizon-projection}, we find that
\begin{align}
    T&=T^{(0)}+\alpha'\delta T,&T^{(0)}&=\frac{1-\zeta^2}{8\pi\mu c_\beta^2},&\delta T&=\frac{c_-s_\beta^2(1-\zeta^2)(1-6\zeta^2+\zeta^4)}{256\pi\mu^3c_\beta^4},\nn\\
    \Omega_H&=\Omega_H^{(0)}+\alpha'\delta\Omega_H,&
 \Omega_H^{(0)}&=\frac{\zeta}{2\mu c_\beta^2},&\delta\Omega_H&=\frac{c_-s_\beta^2\zeta (1-6\zeta^2+\zeta^4)}{64\mu^3c_\beta^4},
 \nonumber\\
     \Phi&=\Phi^{(0)}+\alpha'\delta\Phi,&
 \Phi^{(0)}&=\frac{\sqrt{2}s_\beta}{c_\beta},&\delta\Phi&=-\frac{c_-s_\beta (1-6\zeta^2+\zeta^4)}{16\sqrt{2}\mu^2c_\beta^3}.\label{eq:unshiftedPotentials}
\end{align}
Extremality occurs when $T=0$, so we see that $\chi=1$ (or, equivalently, $\zeta=1$) still corresponds to extremality for the four-derivative solution. Note also that all corrections to the thermodynamics vanish for $\beta=0$, which corresponds to the Kerr solution.

For a stationary horizon with bifurcation surface $\mathcal B$, the
Iyer--Wald entropy is~\cite{Wald:1993nt,Iyer:1994ys}
\begin{equation}
 S_{\rm W}=-2\pi\int_{\mathcal B}\dd^2x\,\sqrt{\gamma_{H}}\,
 \frac{\partial\mathcal L}{\partial R_{\mu\nu\rho\sigma}}\,
 \epsilon_{\mu\nu}\epsilon_{\rho\sigma},
 \label{eq:wald-offshell}
\end{equation}
where $\gamma_{H}$ is the determinant of the induced metric on $\mathcal B$ and $\epsilon_{\mu\nu}$ is the unit binormal, with $\epsilon_{\mu\nu}\epsilon^{\mu\nu}=-2$.
To avoid gauge ambiguities, we use the dualized frame $\mathcal L_\varphi$~\cite{Elgood:2020nls,Cano:2021rey}. Writing $S=S^{(0)}+\alpha'\delta S$, we find that
\begin{equation}
 S^{(0)}=\frac{4\pi\mu^2 c_\beta^2}{1+\zeta^2},\qquad\delta S=\frac{\pi c_+}{2}+
 \frac{\pi s_\beta^2}{8(1+\zeta^2)}
 \big[c_1(5+10\zeta^2-3\zeta^4)+c_2(3-2\zeta^2+3\zeta^4)\big].
 \label{eq:th12-rawhorizon}
\end{equation}
Combining this with~\eqref{eq:unshiftedCharges} and~\eqref{eq:unshiftedPotentials}, we check that the entropy
satisfies the first law,
\begin{equation}
 \dd M=T\,\dd S+\Omega_H\,\dd J+\Phi\,\dd Q .
 \label{eq:th12-firstlaw}
\end{equation}

The Euclidean action is given by
\begin{equation}
    I=-\frac{1}{16\pi}\int_{\mathcal M}\dd[4]x\,\mathcal L_{\rm het}-\frac{1}{8\pi}\int_{\partial\mathcal M}\dd[3]x\sqrt{h}\, e^{-2\phi}\qty(K-K_0),
\end{equation}
where $h$ is the induced metric on the boundary $\partial\mathcal M$, $K$ is the extrinsic curvature of $\partial\mathcal M$ embedded in $\mathcal M$, and $K_0$ is the extrinsic curvature of a reference background. Note that while a four-derivative Gibbons-Hawking-York term is formally required to have a well-defined action principle, it will not contribute to the on-shell action. Evaluating this integral gives the on-shell action
\begin{equation}
    I=\frac{4\pi\mu^2c_\beta^2}{1-\zeta^2}
 -\alpha'\left[\frac{\pi c_+c_\beta^2}{2}
 +\frac{\pi c_-s_\beta^2(1-6\zeta^2+\zeta^4)}
              {8(1-\zeta^2)}\right].
\end{equation}
From $I=T^{-1}G$, we get the free energy
\begin{equation}
    G=\frac{\mu}{2}-\alpha'\frac{c_+(1-\zeta^2)}{16\mu}.
\end{equation}
It is easy to check that these quantities obey the quantum statistical relation,
\begin{equation}
    G=M-TS-\Omega_HJ-\Phi Q.
\end{equation}

\subsection{Parameter shifts at fixed conserved charges}\label{sec:shiftThermo}
From~\eqref{eq:unshiftedCharges}, we see that the solution-generating procedure shifts the charges. We will choose to absorb these shifts into the integration constants. As such, we shift
\begin{align}
\mu&\to\mu+\alpha'\frac{c_+s_\beta^2(1-\zeta^2)}{8\mu c_\beta^2},\qquad s_\beta\to s_\beta-\alpha'\frac{c_+s_\beta(1-\zeta^2)}{8\mu^2},\nn\\
\zeta&\to\zeta-\alpha'\frac{c_{-}s^{2}_{\beta}\zeta\left(\zeta^{6}-\zeta^{4}+3\zeta^{2}+5\right)}{32c^{2}_{\beta}\mu^{2}(\zeta^{2}-1)}.\label{eq:fixedQshift}
\end{align}
This fixes $\delta M=\delta Q=\delta J=0$ in terms of the shifted parameters. Thus, after performing the shift~\eqref{eq:fixedQshift}, we have the relations
\begin{equation}
    \mu=\frac{M^2-2Q^2}{M},\qquad a=\frac{J}{M},\qquad \tanh\frac\beta2=\sqrt2 \frac QM.
\end{equation}
Applying \eqref{eq:fixedQshift} to the other thermodynamic quantities gives
\begin{align}
 \delta T&=\frac{s_\beta^2}{256\pi\mu^3 c_\beta^4(1-\zeta^2)}
 \big[c_1(5-30\zeta^2+20\zeta^4-10\zeta^6-\zeta^8)+c_2(1+\zeta^2)^2(3+\zeta^4)\big],\nonumber\\
 \delta\Omega_H&=\frac{s_\beta^2\zeta
 [c_1(5-6\zeta^2+5\zeta^4)-c_2(1+\zeta^2)^2]}
 {32\mu^3c_\beta^4(1-\zeta^2)},\nonumber\\
 \delta S&=\frac{\pi c_+}{2}
     +\frac{\pi s_\beta^2}{8(1-\zeta^2)}\big[c_1(5-10\zeta^2+\zeta^4)+c_2(1+\zeta^2)(3-\zeta^2)\big],\nonumber\\
 \delta\Phi&=-\frac{s_\beta}{16\sqrt2\mu^2c_\beta^3}\big[c_1(5-10\zeta^2+\zeta^4)+c_2(1+\zeta^2)(3-\zeta^2)\big],\nn\\
 \delta G&=-\frac{c_+(1-\zeta^2)}{16\mu c_\beta^2},\nonumber\\
 \delta I&=-\frac{\pi c_+}{2}
 -\frac{\pi s_\beta^2}{8(1-\zeta^2)^3}\big[c_1(5-30\zeta^2+20\zeta^4-10\zeta^6-\zeta^8)+c_2(1+\zeta^2)^2(3+\zeta^4)\big].
 \label{eq:th12-actioncharges}
\end{align}
One immediately notices a pole at $\zeta=\pm1$. Na\"ively, this appears to be a divergence at extremality; however,~\eqref{eq:fixedQshift} shifts the extremality condition from $\chi=1$ to
\begin{equation}
    \chi=1-\alpha'\frac{c_-s_\beta^2}{8\mu^2c_\beta^2}.\label{eq:extremality}
\end{equation}
Indeed, we see that $\zeta=\pm1$ in the shifted parameters~\eqref{eq:fixedQshift} corresponds to a complex $\zeta=\pm(1-i s_\beta\sqrt{\alpha'c_-}/(2c_\beta\mu)+\mathcal O(\alpha'))$ in the original parameters, which is why there are no (real) poles in~\eqref{eq:unshiftedPotentials} and~\eqref{eq:th12-rawhorizon}. In terms of the charges, the four-derivative extremality bound~\eqref{eq:extremality} now reads
\begin{equation}
    |J|=M^2-2Q^2-\frac{\alpha'c_-Q^2}{4(M^2-2Q^2)}.\label{eq:extremalityQ}
\end{equation}
The four-derivative corrections to the extremality bound diverge as $M\to\sqrt2\,Q$.

\begin{figure}[tbp]
 \centering
 \includegraphics[width=1\linewidth]{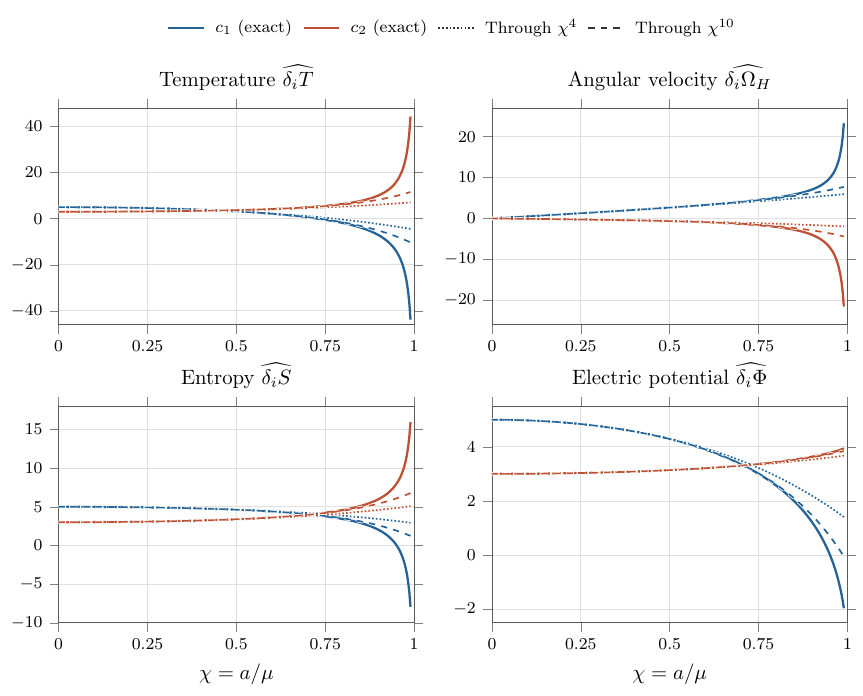}
 \caption{Temperature, angular velocity, entropy and electric-potential corrections at fixed $M,Q,J$ for the two four-derivative couplings. Solid curves show the exact spin dependence. Dotted and dashed curves show the Taylor expansions through $\chi^4$ and $\chi^{10}$, respectively.}
 \label{fig:th12-spin}
\end{figure}

To compare the spin dependence of the two four-derivative interactions $\mathcal L_1$ and $\mathcal L_2$, we define $\delta=c_1\delta_1+c_2\delta_2$ and dimensionless variations
\begin{align}
 \widehat{\delta_i T}&=\frac{256\pi\mu^3c_\beta^4}{s_\beta^2}\,\delta_i T,
 &\widehat{\delta_i\Omega_H}&=\frac{64\mu^3c_\beta^4}{s_\beta^2}\,\delta_i\Omega_H,\nonumber\\
 \widehat{\delta_i S}&=\frac{8}{\pi s_\beta^2}
                   \left(\delta_i S-\frac{\pi}{2}\right),
 &\widehat{\delta_i\Phi}&=-\frac{16\sqrt{2}\mu^2c_\beta^3}{s_\beta}\,\delta_i\Phi,
 \label{eq:th12-hats}
\end{align}
where $i=1,2$. Thus, from~\eqref{eq:th12-actioncharges}, we find
\begin{align}
 \big(\widehat{\delta_1T},\widehat{\delta_2T}\big)
 &=\frac{1}{1-\zeta^2}\big(5-30\zeta^2+20\zeta^4-10\zeta^6-\zeta^8,\,
                           (1+\zeta^2)^2(3+\zeta^4)\big),\nonumber\\
 \big(\widehat{\delta_1\Omega_H},\widehat{\delta_2\Omega_H}\big)
 &=\frac{2\zeta}{1-\zeta^2}\big(5-6\zeta^2+5\zeta^4,\,-(1+\zeta^2)^2\big),\nonumber\\
 \big(\widehat{\delta_1 S},\widehat{\delta_2 S}\big)
 &=\frac{1}{1-\zeta^2}\big(5-10\zeta^2+\zeta^4,\,(1+\zeta^2)(3-\zeta^2)\big),\nonumber\\
 \big(\widehat{\delta_1\Phi},\widehat{\delta_2\Phi}\big)
 &=\big(5-10\zeta^2+\zeta^4,\,(1+\zeta^2)(3-\zeta^2)\big).
 \label{eq:th12-hat-pair}
\end{align}
Figure~\ref{fig:th12-spin} compares these functions with their Taylor expansions in $\chi=a/\mu$.

\FloatBarrier

\section{Thermodynamics in natural variables}
\label{sec:signed}
We now recast the thermodynamics in the language of natural variables.
The inner and outer horizons have associated temperature, electric potential, angular velocity, entropy, and on-shell action that we will label $\beta_\pm=T_\pm^{-1}$, $\Phi_\pm$, $\Omega_{H,\pm}$, $S_\pm$, and $I_\pm$, respectively. We then define the left-/right-moving thermodynamics in natural variables~\mbox{\cite{Hristov:2023cuo,Hristov:2023sxg}}
\begin{align}
\beta_{l,r} & =\frac{1}{2}(\beta_{+}\pm\beta_{-}),&\omega_{l,r}&=\frac{1}{2}(\beta_{+}\Omega_{H,+}\pm\beta_{-}\Omega_{H,-}),&\varphi_{l,r} & =\frac{1}{2}(\beta_{+}\Phi_{+}\pm\beta_{-}\Phi_{-}),\nn\\
S_{l,r}&=\frac{1}{2}(S_{+}\pm S_{-}),&I_{l,r} & =\frac{1}{2}(I_{+}\pm I_{-}),
\label{eq:signed-halfsum}
\end{align}
where the top sign corresponds to the ``$l$'' label and the bottom sign corresponds to the ``$r$'' label. Note that the sums and differences are taken at fixed charge.
These satisfy the first laws and quantum
statistical relations
\begin{align}
 I_s&=\beta_s M-\varphi_s Q-\omega_s J-S_s, \cr
 \beta_{s}\delta M&=\delta S_{s}+\varphi_{s}\delta Q+\omega_{s}\delta J.
 \label{eq:signed-first}
\end{align}
where $s=l,r$. We expect that this continues to hold with the addition of $\alpha'$ corrections~\cite{Hu:2025ogz}.

\subsection{Thermodynamics as a function of charges}
In terms of the background horizon radii $r_\pm$ and the boost parameter $\beta$, we may write
\begin{equation}
 r_++r_-=2\mu,\qquad r_+-r_-=2\sqrt{\mu^2-a^2},\qquad r_+r_-=a^2.
\end{equation}
Computing \eqref{eq:signed-halfsum} for the fixed-charge thermodynamics of Section~\ref{sec:shiftThermo} gives the left-moving sector in terms of $(r_+,r_-,\beta)$,
\begin{align}
 \beta_l &= 2\pi(r_++r_-)c_\beta^2
 -\pi\alpha' s_\beta^2\left[\frac{4c_1}{r_++r_-}
   +\frac{c_-(r_++r_-)}{4r_+r_-}\right],\nonumber\\
 \varphi_l &= 2\sqrt{2}\pi(r_++r_-)c_\beta s_\beta
 +\frac{\pi\alpha' s_\beta}{2\sqrt{2}(r_++r_-)c_\beta}
 \left[\frac{c_-(r_++r_-)^2(1-s_\beta^2)}{r_+r_-}-16c_1c_\beta^2\right],\nonumber\\
 \omega_l &= -\frac{\pi\alpha'c_-(r_++r_-)s_\beta^2}{4a^3c_\beta^2},\nonumber\\
 S_l &= \frac{\pi}{2}(r_++r_-)^2c_\beta^2
 +\frac{\pi\alpha'}{2}\left[c_1(1+2s_\beta^2)+c_2
   -\frac{c_-(r_++r_-)^2s_\beta^2}{8r_+r_-}\right],\nonumber\\
 I_l &= \frac{\pi}{2}(r_++r_-)^2c_\beta^2
 -\frac{\pi\alpha'}{2}\left[c_1(1+2s_\beta^2)+c_2
   +\frac{c_-(r_++r_-)^2s_\beta^2}{8r_+r_-}\right].
 \label{eq:signed-left-rprm}
\end{align}
Likewise, the right-moving sector is given by
\begin{align}
 \beta_r &= \frac{2\pi(r_++r_-)^2c_\beta^2}{r_+-r_-}
 +\frac{\pi\alpha'c_-(r_++r_-)^4s_\beta^2}{4r_+r_-(r_+-r_-)^3},\nonumber\\
 \varphi_r &= \frac{2\sqrt{2}\pi(r_++r_-)^2c_\beta s_\beta}{r_+-r_-}\nonumber\\
 &\quad+\frac{\pi\alpha'c_-s_\beta}{2\sqrt{2}\,r_+r_-(r_+-r_-)^3c_\beta}
 \big[(r_++r_-)^4s_\beta^2-(r_+-r_-)^2(r_+^2-6r_+r_-+r_-^2)\big],\nonumber\\
 \omega_r &= \frac{4\pi a}{r_+-r_-}
 +\frac{\pi\alpha'c_-(r_+^4-2r_+^3r_-+10r_+^2r_-^2-2r_+r_-^3+r_-^4)s_\beta^2}
       {4a^3(r_+-r_-)^3c_\beta^2},\nonumber\\
 S_r &= \frac{\pi}{2}(r_+^2-r_-^2)c_\beta^2
 +\frac{\pi\alpha'c_-(r_++r_-)(r_+^2-6r_+r_-+r_-^2)s_\beta^2}
       {16r_+r_-(r_+-r_-)},\nonumber\\
 I_r &= \frac{\pi(r_++r_-)^3c_\beta^2}{2(r_+-r_-)}
 +\frac{\pi\alpha'c_-(r_++r_-)^5s_\beta^2}{16r_+r_-(r_+-r_-)^3}.
 \label{eq:signed-right-rprm}
\end{align}

Eliminating $(r_\pm,\beta)$ in favour of the charges $(M,Q,J)$ via 
\begin{equation}
 r_\pm=\frac{M^2-2Q^2\pm D}{M},\qquad D=\sqrt{(M^2-2Q^2)^2-J^2},\qquad s_\beta^2=\frac{2Q^2}{M^2-2Q^2},
 \label{eq:signed-charge-parameters}
\end{equation}
gives entropies
\begin{align}
 S_l &= 2\pi(M^2-2Q^2) +\frac{\pi\alpha'}{2}\!\left[c_1\frac{M^2+2Q^2}{M^2-2Q^2}+c_2-c_-\frac{Q^2(M^2-2Q^2)}{J^2}\right] ,\nonumber\\
 S_r &= 2\pi D +\frac{\pi\alpha' c_-Q^2}{2}\left(\frac D{J^2}-\frac1D\right) .
 \label{eq:signed-entropies}
\end{align}
The even and odd parts of the on-shell action give
\begin{align}
 I_l &= 2\pi(M^2-2Q^2) -\frac{\pi\alpha'}{2}\!\left[c_1\frac{M^2+2Q^2}{M^2-2Q^2}+c_2+c_-\frac{Q^2(M^2-2Q^2)}{J^2}\right] ,\nonumber\\
 I_r &= \frac{2\pi(M^2-2Q^2)^2}{D}
 +\frac{\pi\alpha' c_-Q^2(M^2-2Q^2)^4}{2D^3J^2} .
 \label{eq:signed-actions}
\end{align}
The left potentials are
\begin{align}
 \beta_l&=4\pi M -\pi\alpha' M Q^2\!\left[\frac{4c_1}{(M^2-2Q^2)^2}+\frac{c_-}{J^2}\right] ,\nonumber\\
 \varphi_l&=8\pi Q +\pi\alpha' Q\!\left[\frac{c_-(M^2-4Q^2)}{J^2}-\frac{4c_1M^2}{(M^2-2Q^2)^2}\right],\nn\\
 \omega_l&=-\pi\alpha' c_-Q^2\frac{M^2-2Q^2}{J^3},
\end{align}
and the right potentials are
\begin{align}
 \beta_r &=\frac{4\pi M(M^2-2Q^2)}{D}
 +\frac{\pi\alpha'c_- M Q^2(M^2-2Q^2)^3}{D^3J^2} ,\nonumber\\
 \varphi_r &=\frac{8\pi Q(M^2-2Q^2)}{D}
 +\pi\alpha' c_-Q\left[\frac{2Q^2(M^2-2Q^2)^3}{D^3J^2}-\frac D{J^2}+\frac1D\right] ,\nonumber\\
 \omega_r &=\frac{2\pi J}{D}
 +\pi\alpha'c_- Q^2\frac{2D^4+D^2J^2+J^4}{2D^3J^3} .
\end{align}

\subsection{Thermodynamics as a function of potentials}
We now pass from fixed conserved charges to fixed natural potentials in each sector. In the right-moving sector, we shift $(r_+,r_-,s_\beta)\mapsto(r_++\alpha'\delta r_+,\,r_-+\alpha'\delta r_-,\,s_\beta+\alpha'\delta s_\beta)$ with
\begin{align}
 \delta r_+ &= \frac{c_-(r_-^2-2r_+r_-+5r_+^2)s_\beta^2}
                    {8r_+(r_+-r_-)(r_++r_-)c_\beta^2},&
 \delta r_- &= -\frac{c_-(5r_-^2-2r_+r_-+r_+^2)s_\beta^2}
                     {8r_-(r_+-r_-)(r_++r_-)c_\beta^2},\nonumber\\
 \delta s_\beta &= \frac{c_-(r_+^2-6r_+r_-+r_-^2)s_\beta}
                        {8r_+r_-(r_++r_-)^2},
 \label{eq:signed-right-shifts}
\end{align}
so that $(\beta_r,\varphi_r,\omega_r)$ retain their leading forms in terms of the redefined parameters. This then gives the right-moving quantities at fixed $(\beta_r,\varphi_r,\omega_r)$,
\begin{align}
 \beta_r &= \frac{2\pi(r_++r_-)^2c_\beta^2}{r_+-r_-},\qquad
 \varphi_r = \frac{2\sqrt{2}\pi(r_++r_-)^2c_\beta s_\beta}{r_+-r_-},\qquad
 \omega_r = \frac{4\pi a}{r_+-r_-},\nonumber\\
 S_r &= \frac{\pi}{2}(r_+^2-r_-^2)c_\beta^2
 +\frac{\pi\alpha'c_-(r_+-r_-)(3r_+^2-2r_+r_-+3r_-^2)s_\beta^2}
       {16r_+r_-(r_++r_-)},\nonumber\\
 I_r &= \frac{\pi(r_++r_-)^3c_\beta^2}{2(r_+-r_-)}
 -\frac{\pi\alpha'c_-(r_++r_-)(r_+^2-6r_+r_-+r_-^2)s_\beta^2}
       {16r_+r_-(r_+-r_-)},\nonumber\\
 M &= \frac12(r_++r_-)c_\beta^2
 +\frac{\alpha'c_-(r_+^2-6r_+r_-+r_-^2)s_\beta^2}
       {16r_+r_-(r_++r_-)},\nonumber\\
 Q &= \frac{(r_++r_-)c_\beta s_\beta}{2\sqrt{2}}
 +\frac{\alpha'c_-(r_+^2-6r_+r_-+r_-^2)c_\beta s_\beta}
       {16\sqrt{2}\,r_+r_-(r_++r_-)},\nonumber\\
 J &= \frac12 a(r_++r_-)c_\beta^2
 -\frac{\alpha'c_-(r_+^4-2r_+^3r_-+10r_+^2r_-^2-2r_+r_-^3+r_-^4)s_\beta^2}
       {32a^3(r_++r_-)}.
 \label{eq:signed-right-fixedpot}
\end{align}
To express the right-moving action and entropy purely in terms of $(\beta_r,\varphi_r,\omega_r)$ for $J\ne0$ and $2\beta_r^2>\varphi_r^2$, we invert the potentials in \eqref{eq:signed-right-fixedpot}:
\begin{equation}
 r_\pm=\frac{(\sqrt{\omega_r^2+4\pi^2}\pm2\pi)(2\beta_r^2-\varphi_r^2)}
            {4\beta_r(\omega_r^2+4\pi^2)},\qquad
 a=\frac{\omega_r(2\beta_r^2-\varphi_r^2)}{4\beta_r(\omega_r^2+4\pi^2)},\qquad
 s_\beta=\frac{\varphi_r}{\sqrt{2\beta_r^2-\varphi_r^2}}.
 \label{eq:signed-charge-inverse}
\end{equation}
Substituting \eqref{eq:signed-charge-inverse} into \eqref{eq:signed-right-fixedpot} gives
\begin{align}
 I_r(\beta_r,\varphi_r,\omega_r)
 &=\frac{2\beta_r^2-\varphi_r^2}{8\sqrt{\omega_r^2+4\pi^2}}
 +\frac{\alpha'c_-\varphi_r^2\sqrt{\omega_r^2+4\pi^2}}{8(2\beta_r^2-\varphi_r^2)}
 \left(1-\frac{4\pi^2}{\omega_r^2}\right) ,
 \label{eq:signed-right-legendre}
\end{align}
and
\begin{align}
 S_r(\beta_r,\varphi_r,\omega_r)
 &=\frac{\pi^2(2\beta_r^2-\varphi_r^2)}
    {2(\omega_r^2+4\pi^2)^{3/2}}
 +\frac{\pi^2\alpha'c_-\varphi_r^2(\omega_r^2+12\pi^2)}
 {2(2\beta_r^2-\varphi_r^2)\omega_r^2\sqrt{\omega_r^2+4\pi^2}} .
\end{align}
We note that when $c_1=c_2$, all $\alpha'$ corrections in the right sector vanish.

In the left-moving sector, $\omega_l$ vanishes at two derivatives, whereas the leading expressions for $\beta_l,\varphi_l,S_l,I_l,M,Q$ depend only on $r_++r_-$ and $s_\beta$. Shifting these two combinations by
\begin{align}
 \delta(r_++r_-) &= \frac{s_\beta^2\big[3c_-(r_++r_-)^2-16c_1r_+r_-\big]}
                         {8r_+r_-(r_++r_-)c_\beta^2},&
 \delta s_\beta &= \frac{2c_1s_\beta}{(r_++r_-)^2}
                  -\frac{c_-s_\beta}{8r_+r_-},
 \label{eq:signed-left-shifts}
\end{align}
fixes $\beta_l$ and $\varphi_l$ to their leading forms while leaving $\omega_l$ unchanged through $\mathcal O(\alpha')$. Any $\mathcal O(\alpha')$ shift of $r_+r_-$ drops out of $S_l,I_l,M,Q$ at first order. The left-moving quantities at fixed $(\beta_l,\varphi_l,\omega_l)$ are therefore
\begin{align}
 \beta_l &= 2\pi(r_++r_-)c_\beta^2,\qquad
 \varphi_l = 2\sqrt{2}\pi(r_++r_-)c_\beta s_\beta,\qquad
 \omega_l = -\frac{\pi\alpha'c_-(r_++r_-)s_\beta^2}{4a^3c_\beta^2},\nonumber\\
 S_l &= \frac{\pi}{2}(r_++r_-)^2c_\beta^2
 +\frac{\pi\alpha'}{2}\left[c_1(1+2s_\beta^2)+c_2
   +\frac{3c_-(r_++r_-)^2s_\beta^2}{8r_+r_-}\right],\nonumber\\
 I_l &= \frac{\pi}{2}(r_++r_-)^2c_\beta^2
 -\frac{\pi\alpha'}{2}\left[c_1(1+2s_\beta^2)+c_2
   -\frac{3c_-(r_++r_-)^2s_\beta^2}{8r_+r_-}\right],\nonumber\\
 M &= \frac12(r_++r_-)c_\beta^2
 +\alpha' s_\beta^2\left[\frac{c_1}{r_++r_-}
   +\frac{c_-(r_++r_-)}{16r_+r_-}\right],\nonumber\\
 Q &= \frac{(r_++r_-)c_\beta s_\beta}{2\sqrt{2}}
 +\frac{\alpha' s_\beta}{\sqrt{2}\,c_\beta}\left[\frac{c_1c_\beta^2}{r_++r_-}
   -\frac{c_-(r_++r_-)(1-s_\beta^2)}{16r_+r_-}\right],\nonumber\\
 J &= \frac12 a(r_++r_-)c_\beta^2+\mathcal O(\alpha').
 \label{eq:signed-left-fixedpot}
\end{align}
For $c_1\ne c_2$, $\varphi_l\ne0$ and
$2\beta_l^2>\varphi_l^2$, the left potentials
$(\beta_l,\varphi_l,\delta\omega_l)$ give the leading parameters
\begin{equation}
 r_++r_-=\frac{2\beta_l^2-\varphi_l^2}{4\pi\beta_l},\qquad
 s_\beta=\frac{\varphi_l}{\sqrt{2\beta_l^2-\varphi_l^2}},\qquad
 a=\frac{1}{2\beta_l}
    \left[-\frac{c_-\varphi_l^2(2\beta_l^2-\varphi_l^2)}
                 {4\,\delta\omega_l}\right]^{1/3}.
 \label{eq:signed-left-inverse}
\end{equation}
Since the leading action and entropy are independent
of $a$, this inversion suffices to evaluate their first-order terms.
Substituting \eqref{eq:signed-left-inverse} into \eqref{eq:signed-left-fixedpot}
gives
\begin{align}
 I_l(\beta_l,\varphi_l,\delta\omega_l)&=\frac{2\beta_l^2-\varphi_l^2}{16\pi}
 -\frac{\pi\alpha'}{2}\left(c_1\frac{2\beta_l^2+\varphi_l^2}{2\beta_l^2-\varphi_l^2}+c_2\right)\nonumber\\
 &\quad-\frac{3\alpha'}{16\pi}
 \left[-\frac{c_-\varphi_l^2(2\beta_l^2-\varphi_l^2)}{4}
              (\delta\omega_l)^2\right]^{1/3},
 \label{eq:signed-left-legendre}
\end{align}
and
\begin{align}
 S_l(\beta_l,\varphi_l,\delta\omega_l)&=\frac{2\beta_l^2-\varphi_l^2}{16\pi}
 +\frac{\pi\alpha'}{2}\left(c_1\frac{2\beta_l^2+\varphi_l^2}{2\beta_l^2-\varphi_l^2}+c_2\right)\nonumber\\
 &\quad-\frac{3\alpha'}{16\pi}
 \left[-\frac{c_-\varphi_l^2(2\beta_l^2-\varphi_l^2)}{4}
              (\delta\omega_l)^2\right]^{1/3}.
 \label{eq:signed-left-entropy-pot}
\end{align}
Differentiating \eqref{eq:signed-left-legendre} at fixed $\alpha'$ gives
\begin{equation}
    M=\pdv{I_l}{\beta_l},\qquad Q=-\pdv{I_l}{\varphi_l},\qquad \alpha' J^{(0)}=-\pdv{I_l}{\delta\omega_l}.
\end{equation}
For $c_1=c_2$, $\delta\omega_l=0$, leaving functions of $(\beta_l,\varphi_l)$ alone.

With these thermodynamics, we have checked that the quantum statistical relation in \eqref{eq:signed-first} indeed holds through $\mathcal O(\alpha')$.

\subsection{BPS limit}
To take the BPS limit, we analytically continue the angular momentum to $J=i J_E$ with $J_E>0$ and take $M\to\sqrt{2}\,Q$, assuming $Q>0$. This describes a complex solution branch at nonzero $J_E$. Recall that $\mathcal L_1$ in~\eqref{eq:HDlags} does not preserve supersymmetry, whereas $\mathcal L_2$ does. In this sense, the limit is more accurately ``BPS-like'' when $c_1\ne 0$.
The right-moving thermodynamics
in \eqref{eq:signed-entropies} and \eqref{eq:signed-actions} give
\begin{align}
 \beta_r^{\rm BPS}&=0,\qquad I_r^{\rm BPS}=0,\qquad
 S_r^{\rm BPS}= 2\pi J_E -\frac{\pi\alpha'c_-Q^2}{J_E} ,\nonumber\\
 \varphi_r^{\rm BPS}&= \frac{2\pi\alpha'c_- Q}{J_E} ,\qquad
 \omega_r^{\rm BPS}= 2\pi i +\frac{i\pi\alpha'c_-Q^2}{J_E^2} .
\end{align}
For $c_1\ne0$, $\delta S_l$ diverges as $2\pi c_1 Q^2/(M^2-2Q^2)$. However, for $c_1=0$, the left-moving thermodynamics are
\begin{align}
 S_l^{\rm BPS}&=-I_l^{\rm BPS}=\frac{\pi\alpha' c_2}{2},\qquad \omega_l^{\rm BPS}=0,\nonumber\\
 \beta_l^{\rm BPS}&=4\sqrt{2}\pi Q-\frac{\sqrt{2}\pi\alpha' c_2 Q^3}{J_E^2},
 &\varphi_l^{\rm BPS}&=8\pi Q-\frac{2\pi\alpha' c_2 Q^3}{J_E^2}.
\end{align}
We see that the corrected thermodynamics blow up as $J_E\to 0$, which complicates the relationship with the real slice.

\section{Multipole moments}
\label{sec:multipoles}
We now extract the electromagnetic and gravitational multipole moments using the approach of Thorne~\cite{Thorne:1980ru}. We transform from Boyer-Lindquist coordinates \((r, x)\) to asymptotically Cartesian mass-centered (ACMC) coordinates \((r_S, x_S)\) defined by~\cite{Cano:2022wwo,Bena:2020uup}
\begin{equation}
   r_S\sqrt{1-x_S^2}=\sqrt{r^2+a^2}\sqrt{1-x^2},\qquad r_Sx_S=rx\ ,
\label{eq:ACMC} 
\end{equation}
It will be convenient to define a new radial coordinate $R$ by
\begin{align}
 r_S&=R+\mu\sqrt{\frac{2}{1+\sqrt{1+4a^2x^2_S/R^2}}}+\frac{\mu^2}{R}\left[\frac{5}{2(1+\sqrt{1+4a^2x^2_S/R^2})}-\frac{1}{\sqrt{1+4a^2x^2_S/R^2}}\right].
 \label{eq:mp-radial}
\end{align}
This preserves the highest harmonics in the moment expansion, as we show in Appendix~\ref{app:mp-acmc}.
Thus, the Einstein-frame metric and gauge field take the asymptotic form
\begin{align}
 g^{(E)}_{tt}
 &=-1+2\sum_{\ell=0}^{\infty}\frac{1}{R^{\ell+1}}
 \left[M_\ell P_\ell+\sum_{j=0}^{\ell-1}C^M_{\ell j}P_j\right],\nn\\
 g^{(E)}_{ty}
 &=-2\qty(1-x_S^2)\sum_{\ell=1}^{\infty}\frac{1}{R^\ell}
 \left[\mathcal S_\ell\frac{P'_\ell}{\ell}
       +\sum_{j=1}^{\ell-1}C^S_{\ell j}\frac{P'_j}{j}\right],\nn\\
 \mathcal A_t
 &=4\sum_{\ell=0}^{\infty}\frac{1}{R^{\ell+1}}
 \left[\mathcal Q_\ell P_\ell+\sum_{j=0}^{\ell-1}C^Q_{\ell j}P_j\right],\nn\\
 \mathcal A_y
 &=4\qty(1-x_S^2)\sum_{\ell=1}^{\infty}\frac{1}{R^\ell}
 \left[\mathcal P_\ell\frac{P'_\ell}{\ell}
       +\sum_{j=1}^{\ell-1}C^P_{\ell j}\frac{P'_j}{j}\right],
 \label{eq:mp-extract}
\end{align}
where $P_j=P_j(x_S)$ are Legendre polynomials, and $P'_j=\dd P_j/\dd x_S$. We choose the gauge so that $\mathcal A_t$ vanishes at infinity and $\mathcal A_y$ is regular on the rotation axis. Here $C^M_{\ell j},C^Q_{\ell j},C^S_{\ell j},C^P_{\ell j}$ are gauge-dependent and unphysical~\cite{Thorne:1980ru}. $M_\ell$ are the mass multipole moments, $\mathcal S_\ell$ are the current multipole moments, $\mathcal Q_\ell$ are the electric multipole moments, and $\mathcal P_\ell$ are the magnetic multipole moments.

The two-derivative multipole moments are given by~\cite{Hu:2025aji}
\begin{align}
 M_{2k}^{(0)}&=(-a^2)^kM^{(0)},&
 \mathcal S_{2k+1}^{(0)}&=(-a^2)^kJ^{(0)},\nn\\
 \mathcal Q_{2k}^{(0)}&=(-a^2)^k Q^{(0)},&
 \mathcal P_{2k+1}^{(0)}&=-a(-a^2)^kQ^{(0)},
 \label{eq:mp-tree}
\end{align}
with the moments of opposite parity being zero.
When $Q=0$, Kerr-Sen reduces to Kerr and the gravitational
multipoles obey $M_\ell+i\mathcal S_\ell=M(i a)^\ell$~\cite{Hansen:1974}.

We write the four-derivative multipole moments as
\begin{align}
M_\ell=M^{(0)}_\ell+\alpha'\delta M_\ell,\qquad \mathcal S_\ell=\mathcal S^{(0)}_\ell+\alpha'\delta\mathcal S_\ell,\qquad \mathcal Q_\ell=\mathcal Q^{(0)}_\ell+\alpha'\delta\mathcal Q_\ell,\qquad \mathcal P_\ell=\mathcal P^{(0)}_\ell+\alpha'\delta\mathcal P_\ell.
\end{align}
To keep $M$,$Q$, and $J$ fixed to their two-derivative expressions, we perform the parameter shift~\eqref{eq:fixedQshift}. As such $\delta M_0=\delta\mathcal S_1=\delta\mathcal Q_0=0$. The magnetic dipole becomes simply
\begin{equation}
 \delta\mathcal P_1=\qty[c_1\frac{\zeta(3-\zeta^2)^2}{16(1+\zeta^2)}-c_2\frac{\zeta(1+\zeta^2)}{16}]\frac{Q}{M}.
 \label{eq:mp-dipole}
\end{equation}
More generally, from~\eqref{eq:mp-extract}, we find the relations
\begin{align}
 \delta\mathcal Q_{2k}&=\frac{c_\beta}{\sqrt{2}s_\beta}\delta M_{2k}
 +(-1)^{k+1}2k\,a^{2k-1}\delta\mathcal P_1,\qquad k\geq1,
 \nn\\
 \delta\mathcal P_{2k+1}&=-\frac{c_\beta}{\sqrt{2}s_\beta}\delta\mathcal S_{2k+1}
 +(-1)^k(2k+1)a^{2k}\delta\mathcal P_1,\qquad k\geq0.
 \label{eq:mp-odd}
\end{align}
These expressions are continuous at $\beta=0$.

Reading off the multipole moments from~\eqref{eq:mp-extract} and shifting the parameters as in~\eqref{eq:fixedQshift}, we find that the multipole moments are given by
\begin{align}
 \delta M_2&=c_+\mu s_\beta^2
 \frac{3(1+\zeta^2)^5\arctan\zeta-\zeta(3+14\zeta^2+140\zeta^4-38\zeta^6+25\zeta^8)}{48\zeta^3(1+\zeta^2)^2}
 +c_2\frac{a s_\beta^2\zeta(5-2\zeta^2+\zeta^4)}{4(1+\zeta^2)},\nonumber\\
 \delta M_4&=c_+\mu^3 s_\beta^2
 \frac{\zeta P_{M_4}-15(1+30\zeta^2+\zeta^4)(1+\zeta^2)^5\arctan\zeta}{280\zeta^3(1+\zeta^2)^4}
 -c_2\frac{a^3s_\beta^2\zeta(5-2\zeta^2+\zeta^4)}{2(1+\zeta^2)},\nonumber\\
 \delta M_6&=c_+\mu^5 s_\beta^2
 \frac{15\big[7(1+\zeta^8)+548\zeta^2(1+\zeta^4)+4778\zeta^4\big](1+\zeta^2)^5\arctan\zeta-\zeta P_{M_6}}{3696\zeta^3(1+\zeta^2)^6}\nonumber\\
 &\quad+c_2\frac{3a^5s_\beta^2\zeta(5-2\zeta^2+\zeta^4)}{4(1+\zeta^2)},\nonumber\\
 \delta M_8&=c_+\mu^7 s_\beta^2
 \frac{\zeta P_{M_8}-15Q_{M_8}(1+\zeta^2)^5\arctan\zeta}{25740\zeta^3(1+\zeta^2)^8}
 -c_2\frac{a^7s_\beta^2\zeta(5-2\zeta^2+\zeta^4)}{(1+\zeta^2)},\nonumber\\
 \delta\mathcal S_3&=c_-\mu^2 s_\beta^2
 \frac{\zeta(15+70\zeta^2-48\zeta^4+238\zeta^6+25\zeta^8+4\zeta^{10})-15(1+\zeta^2)^5\arctan\zeta}{40\zeta^2(1+\zeta^2)^3}\nonumber\\
 &\quad-c_2a^3s_\beta^2\frac{1-\zeta^2}{2\mu},\nonumber\\
 \delta\mathcal S_5&=c_-\mu^4 s_\beta^2
 \frac{105(1+14\zeta^2+\zeta^4)(1+\zeta^2)^5\arctan\zeta-\zeta P_{S_5}}{252\zeta^2(1+\zeta^2)^5}
 +c_2a^5s_\beta^2\frac{1-\zeta^2}{\mu},\nonumber\\
 \delta\mathcal S_7&=c_-\mu^6 s_\beta^2
 \frac{\zeta P_{S_7}-105\big[45(1+\zeta^8)+1580\zeta^2(1+\zeta^4)+9934\zeta^4\big](1+\zeta^2)^5\arctan\zeta}{17160\zeta^2(1+\zeta^2)^7}\nonumber\\
 &\quad-3c_2a^7s_\beta^2\frac{1-\zeta^2}{2\mu},\nonumber\\
 \delta\mathcal S_9&=c_-\mu^8 s_\beta^2
 \frac{105Q_{S_9}(1+\zeta^2)^5\arctan\zeta-\zeta P_{S_9}}{170170\zeta^2(1+\zeta^2)^9}
 +2c_2a^9s_\beta^2\frac{1-\zeta^2}{\mu}.
 \label{eq:mp-gravity}
\end{align}
Here, $P_{M_i}$, $Q_{M_8}$, $P_{S_i}$, and $Q_{S_9}$ are polynomials of $\zeta$, which we present in~\eqref{eq:mp-polynomials}. The electromagnetic multipole moments are given by~\eqref{eq:mp-odd} implicitly. Note that all four-derivative corrections to the multipole moments vanish for the Kerr case, $\beta=0$.

\begin{figure}[tbp]
 \centering\includegraphics[width=1\linewidth]{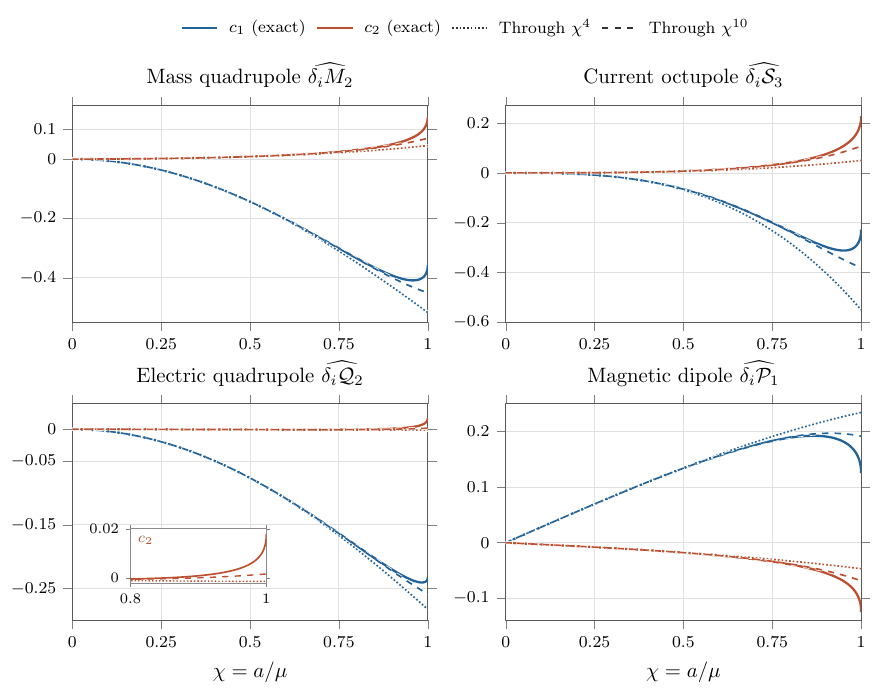}
 \caption{Mass quadrupole, current octupole, electric quadrupole, and magnetic dipole responses to the two interactions at $Q/M=1/2$.
The solid curves show the finite-spin results at first order in \(\alpha'\). The dotted and dashed curves show the slow-rotation expansions through orders \(\chi^4\) and \(\chi^{10}\), respectively.}
 \label{fig:mp-spin-c2}
\end{figure}

These multipole moments were originally computed perturbatively in $\chi=a/\mu=2\zeta/(1+\zeta^2)$. In particular, the $c_1$ series was obtained in Ref.~\cite{Hu:2025aji}, while the $c_2$ series was obtained in Ref.~\cite{Ma:2025vnr}. We find that expanding our finite-spin results indeed reproduces the slow-rotation series through order $\chi^{10}$. In Figure~\ref{fig:mp-spin-c2}, we plot the first corrected moment in each family for comparison with the perturbative expansion. Here, we write $\delta=c_1\delta_1+c_2\delta_2$ and define the dimensionless moments
\begin{align}
 \widehat{\delta_i M_2}&=\frac{\delta_i M_2}{\mu s_\beta^2},&
 \widehat{\delta_i\mathcal S_3}&=\frac{\delta_i\mathcal S_3}{\mu^2 s_\beta^2},\nonumber\\
 \widehat{\delta_i\mathcal Q_2}&=\frac{\delta_i\mathcal Q_2}{Q},&
 \widehat{\delta_i\mathcal P_1}&=\frac{M\delta_i\mathcal P_1}{Q},
 \label{eq:mp-normalization}
\end{align}
where $i=1,2$. The curves are plotted with $Q/M=1/2$, or equivalently, $s_\beta^2=1$ in the fixed-charge parameters. Note that from~\eqref{eq:mp-odd}, we have that
$\widehat{\delta_i\mathcal Q_2}=\widehat{\delta_i M_2}
+\chi\,\widehat{\delta_i\mathcal P_1}$ for this choice of $\beta$.
At each spin, both couplings are compared at the same $M,Q,J$.

\FloatBarrier
\section{Discussion}\label{sec:disc}
In this paper, we have obtained the four-derivative Kerr and Kerr-Sen solutions in heterotic supergravity as exact functions of the spin parameter $\chi$. This allowed us to compute the exact (in $\chi$) thermodynamics and multipole moments for the Kerr-Sen solution, and we have derived the corrected extremality bound. Expanding our closed-form solution, thermodynamic functions, and multipole moments in $\chi$ reproduces the slow-rotation results of Refs.~\cite{Hu:2025aji,Ma:2025vnr}, modulo several minor typographical errors in the latter.

For the extremal Kerr solution, the dilaton blows up on the horizon. As such, the solution presented here does not have a regular extremal horizon when $c_+\ne 0$. This is to be expected: Ref.~\cite{Chen:2018jed} found that the near-horizon extremal Kerr solution has a curvature singularity on the horizon when embedded in the Einstein-dilaton-Gauss-Bonnet theory, but has a regular horizon when embedded in dynamical Chern-Simons theory. This suggests that although the four-derivative corrections have only a perturbative effect away from the horizon, they become a dominant (and destabilizing) effect at the extremal horizon. This is analogous to Ref.~\cite{Horowitz:2023xyl}, where it was observed that metric perturbations generically exhibit a diverging tidal force at the extremal Kerr horizon in the presence of four-derivative corrections. Relatedly, Ref.~\cite{Horowitz:2024kcx} found that five-dimensional Kerr-Newman black holes generically have curvature singularities on the horizon. In this sense, we too find that ``smooth extremal horizons are the exception, not the rule.''

The Kerr solution itself does not receive corrections to the metric in the Einstein frame; only the dilaton and axion receive four-derivative corrections. As such, the thermodynamics and gravitational multipole moments do not receive four-derivative corrections either. It would be interesting to apply the Reall-Santos prescription~\cite{Reall:2019sah} to the four-derivative Kerr solution obtained here to obtain the six-derivative thermodynamics, which would allow us to repeat the analysis of Ref.~\cite{Cano:2021rey} exactly in $\chi$.

From~\eqref{eq:th12-actioncharges}, we see that when $c_1=0$ and $c_2=1$, the  corrections to the entropy are positive, whereas when $c_1=1$ and $c_2=0$, the corrections to entropy becomes negative when 
\begin{equation}
    \frac{\sqrt{2+5s_\beta^2-2\sqrt{1+4s_\beta^2+5s_\beta^4}}}{s_\beta}<|\zeta|<1,
\end{equation}
where we note that the left-hand side is always between 0 and 1. It is only for the Kerr case with $s_\beta=0$ that we do not see a negative entropy correction regime. This is in contradiction to the expectation from the weak gravity conjecture~\cite{Cheung:2018cwt}, although other counterexamples may be found in~\cite{Ma:2022gtm,Wu:2024iiz,Ruiperez:2026rni,Cai:2026sop}.

Extremality occurs when $J$ satisfies~\eqref{eq:extremalityQ}, \emph{i.e.},
 \begin{equation}
     |J|=M^2-2Q^2-\frac{\alpha'Q^2c_-}{4(M^2-2Q^2)},
 \end{equation}
which diverges as $M\to\sqrt2\,Q$. This is because once $M^2-2Q^2$ becomes of order $\alpha'$, we reach an order-of-limits issue~\cite{Cano:2021rey,Wu:2024iiz}. In particular, we should expect an infinite series of corrections to the extremality bound of the form $\sum_ng_n(\alpha'/(M^2-2Q^2))^n$. For $M-2Q^2\sim\mathcal O(1)$, this expansion can be trusted perturbatively in $\alpha'$, but when $M^2-2Q^2\sim\alpha'$, all terms in the expansion become $\mathcal O(1)$. As such, we should not trust the extremality bound close to $M\sim\sqrt2\,Q$.

In the BPS limit, we expect to have an index interpretation only if $\omega_r^{\rm BPS}=2\pi i$ and $\omega_l^{\rm BPS}=0$~\cite{Hu:2025ogz}. Thus, we may consider $c_1=c_2=1$, which gives right-moving thermodynamics
\begin{equation}
 \beta_r^{\rm BPS}=0,\qquad I_r^{\rm BPS}=0,\qquad
 S_r^{\rm BPS}= 2\pi J_E,\qquad \varphi_r^{\rm BPS}=0,\qquad
 \omega_r^{\rm BPS}= 2\pi i,
\end{equation}
as well as $\omega_l^{\rm BPS}=0$. However, the left-moving entropy still diverges as $M^2-2Q^2\to0$. Examples in string theory and modified gravity suggest that higher curvature corrections to the entropy often appear under a square root~\cite{Castro:2007ci,Wu:2024iiz}, so we might ansatz that the entropy takes the form
\begin{equation}
    S_l=2\pi\sqrt{(M^2-2Q^2)^2+\alpha'M^2},
\end{equation}
which is equivalent to~\eqref{eq:signed-entropies} when expanded in small $\alpha'$. In this case, the entropy will have a finite BPS limit $S^{\rm BPS}_l=2\pi M\sqrt{\alpha'}$, which would suggest a black hole with a radius proportional to $\sqrt{\alpha'Q^2}$. However, the action is only supersymmetric when $c_1=0$; with $c_1\ne0$, we do not expect to have an index interpretation. Yet, as we see, the left- and right-moving thermodynamics take the form expected for an index interpretation only with $c_1=c_2$. We leave the resolution of this puzzle to future work.

\acknowledgments
The calculations presented herein were performed with the assistance of AI; however, the authors take full responsibility for the final scientific content of the manuscript. PH is supported by the Postdoctoral Fellowship Program of the China Postdoctoral Science Foundation under Grant No. GZC20252203 and the National Natural Science Foundation of China (NSFC) under Grant No. 12547116. YP and RJS are supported by the National Natural Science Foundation of China (NSFC) under Grants No. 12575076 and No. 12247103.

\appendix
\section{Explicit expressions for Kerr scalars}\label{app:explicitScalars}
\subsection{Generic spin}\label{app:scalars}
We evaluate the real and imaginary parts of Eq.~\eqref{eq:Z} in terms of real expressions. We write
\(\Gamma=|\Gamma|e^{i\tau}\) and \(H=|H|e^{i\eta}\), with
\begin{align}
 |\Gamma|&=\sqrt{\Sigma},& |H|&=\sqrt{\qty(r_+r)^2+\qty(ax\sqrt{\mu^2-a^2})^2},\nn\\
 \tau&=\arctan\!\frac{ax}{r},&\eta&=\arctan\!\frac{ax\sqrt{\mu^2-a^2}}{r_+r}.
\end{align}
The identity \(H^2(1-\xi)=2\mu\Pi\Gamma\), where
\(\Pi=r_+(r-r_-)\), lets us collect the rational terms of
Eq.~\eqref{eq:Z} as \(\sum_{j=1}^3 d_j/\Gamma^j+d_H/H\).
Their radial coefficients are
\begin{align}
 d_1&=-\frac1{4\mu}+\frac1{8r_+}+\frac{2r-\sqrt{\mu^2-a^2}}{8r^2}
       +\frac{\mu^2}{12r\Pi},&
 d_2&=-\frac14+\frac{\mu}{8r},\nonumber\\
 d_3&=-\frac{\mu}{4},&
 d_H&=\frac{\qty(r-\sqrt{\mu^2-a^2})^2}{8r^2}-\frac{\mu^2\sqrt{\mu^2-a^2}}{12r\Pi}.
\end{align}
The coefficient of \(f(\xi)\) is
\(\mu^4a^2(P_f+i Q_f)/(30 H^5)\), where
\begin{align}
 P_f&=2[(r-\mu)^2x^2-a^2]-\Delta(1-x^2),&
 Q_f&=4a(r-\mu)x.
\end{align}
We write \(\xi=\xi_R+i\xi_I=\rho e^{i\lambda}\), with
\begin{align}
 \xi_R&=1-k_\Gamma\cos(\tau-2\eta),&
 \xi_I&=-k_\Gamma\sin(\tau-2\eta),\nonumber\\
 \rho&=|\xi|=\sqrt{\xi_R^2+\xi_I^2},&
 \lambda&=\operatorname{atan2}(\xi_I,\xi_R).
\end{align}
where \(k_\Gamma=2\mu\Pi|\Gamma|/|H|^2\).
The scalar solutions are then given by
\begin{align}
 \delta\phi&=\sum_{j=1}^3\frac{d_j}{|\Gamma|^j}\cos(j\tau)
        +\frac{d_H}{|H|}\cos\eta + A_fJ_f(\psi),\nonumber\\
 \delta\varphi&=2\left[-\sum_{j=1}^3\frac{d_j}{|\Gamma|^j}\sin(j\tau)
        -\frac{d_H}{|H|}\sin\eta + A_fJ_f(\psi-\tfrac{\pi}{2})\right],
 \label{eq:field-real}
\end{align}
where
\begin{equation}
    A_f=\frac{\mu^4a^2}{30|H|^5}\sqrt{P_f^2+Q_f^2},\qquad
 \psi=\operatorname{atan2}(Q_f,P_f)-5\eta .
\end{equation}
Here \(\operatorname{atan2}(Q_f,P_f)=\arg(P_f+iQ_f)\) when
\(A_f\ne0\).
We define \(J_f(\vartheta)=\operatorname{Re}\!\left[e^{i\vartheta}
f(\xi)\right]\), with \(f\) given in~\eqref{eq:field-kernel}.
At \(\xi=0\), \(f(0)=1\) gives \(J_f(\vartheta)=\cos\vartheta\).
For \(\rho>0\), we find
\begin{align}
 J_f(\vartheta)=\frac{5}{2\rho^2}\bigg[&
  2\cos(\vartheta-2\lambda)
  +\frac{\cos(\vartheta-2\lambda+2\eta-\tau)}{k_\Gamma}
  \nonumber\\
  &-\frac{3}{\sqrt{\rho}}\left\{
  L_R\cos(\vartheta-\tfrac52\lambda)
  -L_I\sin(\vartheta-\tfrac52\lambda)
  \right\}\bigg],
\end{align}
where we have defined
\begin{align}
 L_R&=\frac14\log\!\frac{1+\rho+2\sqrt{\rho}\cos(\lambda/2)}
                          {1+\rho-2\sqrt{\rho}\cos(\lambda/2)},&
 L_I&=\frac12\arctan\!\frac{2\sqrt{\rho}\sin(\lambda/2)}{1-\rho}.
\end{align}

\subsection{Extremal limit}\label{app:extremalKerrScalars}
At extremality, taking \(\chi\to1\), we obtain
\begin{align}
 \delta\phi\vert_{\chi=1}&=-\frac{\mu r^3}{\Sigma^3}+\frac{r(2\mu-r)}{2\Sigma^2}-\frac{2r^3-5\mu r^2+2\mu^2r-\mu^3}{8\mu r^2\Sigma}+\frac{3}{16\mu r}-\frac{(2\mu-r)(\Delta+\mu^2)^2}{16\mu r^2\mathcal W}\nn\\
 &\quad+C_R(L_R-1)-C_IL_I,\nn\\[4pt]
 \delta\varphi\vert_{\chi=1}&=\frac{2\mu^2r^2x}{\Sigma^3}+\frac{\mu(r-\mu)x}{\Sigma^2}+\frac{(2r^3-3\mu r^2+\mu^2r-\mu^3)x}{4r^3\Sigma}-\frac{(r-\mu)(\Delta+\mu^2)^2x}{4r^3\mathcal W}\nn\\
 &\quad+2C_I(L_R-1)+2C_R L_I,
\end{align}
where $\Sigma=r^2+\mu^2 x^2$, $\Delta=(r-\mu)^2$ and
\begin{align}
 C_R&=\frac{3}{16\mu r}-\frac{9\Delta^2+2\mu^2\Delta+\mu^4}{16\mu r\mathcal W}+\frac{3r(2\mu-r)^2(\Delta+\mu^2)^2}{8\mu\mathcal W^2},\nn\\
 C_I&=\frac{(r-\mu)x}{4\mathcal W}\left[\frac{3\Delta+\mu^2}{r}+\frac{3(2\mu-r)(\Delta+\mu^2)^2}{\mathcal W}\right],\nn\\
 L_R&=\frac{r}{\sqrt{\mathcal W}}\left[\frac{p}{4}\ln\frac{r^2+\sqrt{\mathcal W}+2rp}{r^2+\sqrt{\mathcal W}-2rp}+\frac{q}{2}\arctan\frac{2rq}{r^2-\sqrt{\mathcal W}}\right],\nn\\
 L_I&=\operatorname{sgn}(x)\frac{r}{\sqrt{\mathcal W}}\left[\frac{q}{4}\ln\frac{r^2+\sqrt{\mathcal W}+2rp}{r^2+\sqrt{\mathcal W}-2rp}-\frac{p}{2}\arctan\frac{2rq}{r^2-\sqrt{\mathcal W}}\right],
\end{align}
with 
 \begin{equation}
     p=\sqrt{\frac{\sqrt{\mathcal W}+r(2\mu-r)}{2}},\qquad  q=\sqrt{\frac{\sqrt{\mathcal W}-r(2\mu-r)}{2}},\qquad \mathcal W=r^2(2\mu-r)^2+4\mu^2\Delta x^2.
 \end{equation}
Here $L_R$ and $ L_I$ satisfy
\begin{align}
    L_R+ i L_I=\frac{1}{\sqrt{\xi}}\text{arctanh}(\sqrt{\xi}), \quad \xi=\frac{r(2\mu-r)-2i\mu(r-\mu)x}{r^2}.
\end{align}

Dualizing $\varphi$ back to a two-form $B=\alpha'c_-\Lambda\,\dd t\land\dd y$, the extremal $\Lambda$ may be written as
\begin{align}
 \Lambda\vert_{\chi=1}&=\frac{7r^2-16\mu r+6\mu^2}{16\mu^2r}-\frac{r(r-\mu)(2r^2-\mu r+\mu^2)}{2\mu\Sigma^2}\nn\\
 &\quad-\frac{(r-\mu)(2r^4-7\mu r^3+4\mu^2r^2-2\mu^3r+\mu^4)}{4\mu^2r^2\Sigma}-\frac{(2\mu-r)(\Delta+\mu^2)^3}{16\mu^2r^2\mathcal W}\nn\\
 &\quad+D_R(L_R-1)+D_IL_I,
\end{align}
where
\begin{align}
 D_R&=\frac{3\mu^2\Delta(1-x^2)\big[r^2(2\mu-r)^2-4\Delta^2x^2\big]}{2r\mathcal W^2},\nn\\
 D_I&=-\frac{3\mu(r-\mu)^3x(1-x^2)}{2r\mathcal W}\left[1+\frac{2r(2\mu-r)(\Delta+\mu^2)}{\mathcal W}\right].
\end{align}
 
\section{Multipole moment calculation}
\label{app:multiStuff}

\subsection{Construction of the radial shift}\label{app:mp-acmc}
In this Appendix, we derive the radial transformation in \eqref{eq:mp-radial}. We will define coordinates
\begin{equation}
    U=\frac{1}{r_S},\qquad Y_S=\frac{x_S}{r_S},\qquad V=\frac{1}{R},\qquad Y=\frac{x_S}{R}.
\end{equation}
Note that a term of the form $U^hY_S^k$ contributes $x_S^k/r_S^{h+k}$. As such, counting powers of $U$ bounds the angular dependence of the far-zone expansion order by order.

In the original Boyer-Lindquist coordinates $(r,x)$, the spatial part of the metric is diagonal. We define the deviations from the flat spatial metric by
\begin{equation}
 d_r=\frac{r^2+a^2}{\Sigma}g^{(E)}_{rr}-1,\quad
 d_x=\frac{1-x^2}{\Sigma}g^{(E)}_{xx}-1,\quad
 d_y=\frac{g^{(E)}_{yy}}{(r^2+a^2)(1-x^2)}-1 .
\end{equation}
In ACMC coordinates, let $\boldsymbol n=\partial_{r_S}$, let $\boldsymbol k$ be the unit vector along the rotation axis,
and set $\boldsymbol m=\boldsymbol k\times\boldsymbol n$. The vector
$\partial_r$ is proportional to $\boldsymbol n+\eta_{\rm obl}\boldsymbol k$,
with $\eta_{\rm obl}=a^2x_S/r^2$. Thus the metric in ACMC coordinates can be written as
\begin{align}
 g^{(E)}_{ij}&=h_0\delta_{ij}+h_1 n_i n_j+h_2(n_i k_j+k_i n_j)
              +h_3k_i k_j+h_4m_i m_j,
\end{align}
where
\begin{align}
    h_0&=1+d_x,\qquad h_1=\frac{d_r-d_x}{1+2\eta_{\rm obl}x_S+\eta_{\rm obl}^2},
 \nonumber\\
 h_2&=\eta_{\rm obl} h_1,\qquad h_3=\eta_{\rm obl}^2h_1,\qquad
 h_4=\frac{d_y-d_x}{1-x_S^2}.
 \label{eq:mp-spatial}
\end{align}
In the far zone, $\delta\phi=\mathcal O(U)$ and $U\Lambda$ is analytic there. Likewise, we find $d_r,d_x,d_y=\mathcal O(U)$. Axial regularity
implies $d_y=d_x$ at $x_S=\pm1$, so $d_y-d_x$ is divisible by
$U(U^2-Y_S^2)$. Consequently,
\begin{equation}
    h_0=1+\mathcal O(U),\qquad h_1=\mathcal O(U),\qquad h_2=\mathcal O(U^2),\qquad h_3=\mathcal O(U^3),\qquad h_4=\mathcal O(U^3).
\end{equation}
Thus, the only tensor that can exceed degree $x_S^{N-1}$ at order $r_S^{-N}$ is $h_1 n_i n_j$. As such, it will suffice to choose a coordinate $R$ such that $h_1=\mathcal O(V^3)$.

Writing $r_S$ as a function $r_S=s(R,x_S)$, the Jacobian of this coordinate transformation is given by
\begin{equation}
    \mathsf J_{ij}=L_s\delta_{ij}+n_i\qty[B_s n_j+\frac{\partial_{x_S} s}{R}k_j],
\end{equation}
where
\begin{equation}
 L_s=\frac{s}{R},\qquad
 B_s=\partial_R s-L_s-\frac{x_S}{R}\partial_{x_S} s.
\end{equation}
The spatial metric transforms under this change of coordinates as $g^{(E)}\to\mathsf J^{\mathsf T}g^{(E)}\mathsf J$. The coefficient of $n_i n_j$ in the transformed metric is then given by
\begin{equation}
 \mathcal H=L_s^2 h_1+2L_s B_s C_s+B_s^2 H_s ,
 \label{eq:mp-htransform}
\end{equation}
where
\begin{equation}
    C_s=h_0+h_1+x_S h_2,\qquad H_s=h_0+h_1+2x_S h_2+x_S^2h_3,
\end{equation}
and all $h_i$ are evaluated at $r_S=s(R,x_S)$.

We have that
\begin{equation}
    \frac{h_1}{h_0}=F_1U+B_1U^2+\mathcal O(U^3),
\end{equation}
where
\begin{equation}
    F_1=\frac{2\mu}{q_0(2q_0^2-1)},\qquad B_1=\frac{4\mu^2}{q_0^2(2q_0^2-1)},\qquad q_0=\sqrt{\frac{1+\sqrt{1+4a^2Y^2}}{2}}.
\end{equation}
Now write $s(R,x_S)=R+f_0(Y)+Vf_1(Y)$. Expanding~\eqref{eq:mp-htransform} at fixed $Y$ gives
\begin{equation}
 \mathcal H=\qty[F_1-2(f_0+2Yf_0')]V+\qty[F_2-4(f_1+Yf_1')]V^2+\mathcal O(V^3),\label{eq:scHeqn}
\end{equation}
where
\begin{equation}
    F_2=B_1-f_0YF_1'+\qty(\frac14-q_0^2)F_1^2.
\end{equation}
The vanishing of the $\mathcal O(V)$ coefficient in~\eqref{eq:scHeqn} gives $f_0=\mu/q_0$. Solving for the vanishing of the $\mathcal O(V^2)$ coefficient then gives
$(Yf_1)'=F_2/4$ with $Y f_1\to0$ at the origin. This gives the coordinate change in Eq.~\eqref{eq:mp-radial}:
\begin{equation}
    r_S=R+\mu\sqrt{\frac{2}{1+\sqrt{1+4a^2Y^2}}}+\mu^2V\left[\frac{5}{2(1+\sqrt{1+4a^2Y^2})}-\frac{1}{\sqrt{1+4a^2Y^2}}\right].
\end{equation}
Since $n_i n_j$ contributes at most two further angular powers, the spatial metric satisfies the ACMC bounds at every order. The scalar moment terms originate in the coefficient of $U$ at fixed $Y_S$, and the axial ones in the coefficient of $U^{-1}$. The replacements $U=V+\mathcal O(V^2)$ and $Y_S=Y+\mathcal O(V)$ preserve both leading coefficients. This proves that the same moments follow from the intermediate spherical chart.

\subsection{Polynomials definitions}
The higher-degree polynomials in \eqref{eq:mp-gravity} are
\begin{align}
P_{M_4}(\zeta) &= 15 + 520\zeta^2 + 2243\zeta^4 + 9264\zeta^6 + 541\zeta^8 + 2152\zeta^{10} + 177\zeta^{12},\nonumber\\
P_{M_6}(\zeta) &= 105 + 8710\zeta^2 + 110926\zeta^4 + 413614\zeta^6 + 1123648\zeta^8 \nonumber\\
&\quad + 389074\zeta^{10} + 334578\zeta^{12} + 50170\zeta^{14} + 1943\zeta^{16},\nonumber\\
P_{M_8}(\zeta) &= 315 + 46620\zeta^2 + 1176193\zeta^4 + 9599560\zeta^6 + 31540566\zeta^8 \nonumber\\
&\quad + 67388160\zeta^{10} + 37609642\zeta^{12} + 24218808\zeta^{14} + 4948351\zeta^{16}\nonumber\\
&\quad + 387556\zeta^{18} + 7877\zeta^{20},\nonumber\\
Q_{M_8}(\zeta) &= 21 + 3010\zeta^2 + 64187\zeta^4 + 314588\zeta^6 + 64187\zeta^8 + 3010\zeta^{10} + 21\zeta^{12},\nonumber\\
P_{S_5}(\zeta) &= 105 + 1960\zeta^2 + 7861\zeta^4 + 4912\zeta^6 + 18523\zeta^8 \nonumber\\
&\quad + 4280\zeta^{10} + 807\zeta^{12} + 16\zeta^{14},\nonumber\\
P_{S_7}(\zeta) &= 4725 + 187950\zeta^2 + 1857590\zeta^4 + 6484790\zeta^6 + 7290752\zeta^8 \nonumber\\
&\quad + 12332170\zeta^{10} + 4116810\zeta^{12} + 907410\zeta^{14} + 53515\zeta^{16} + 512\zeta^{18},\nonumber\\
P_{S_9}(\zeta) &= 24255 + 1625820\zeta^2 + 29973741\zeta^4 + 210507976\zeta^6 + 654692990\zeta^8 \nonumber\\
&\quad + 869809920\zeta^{10} + 1092639874\zeta^{12} + 449786168\zeta^{14} + 113580563\zeta^{16} \nonumber\\
&\quad + 11030052\zeta^{18} + 358721\zeta^{20} + 2048\zeta^{22},\nonumber\\
Q_{S_9}(\zeta) &= 231 + 14406\zeta^2 + 216265\zeta^4 + 870932\zeta^6 + 216265\zeta^8 \nonumber\\
&\quad + 14406\zeta^{10} + 231\zeta^{12}.
 \label{eq:mp-polynomials}
\end{align}

\bibliographystyle{JHEP}
\bibliography{references}

\end{document}